\documentclass[draftclsnofoot,onecolumn,12pt]{IEEEtran}

\usepackage{cite}
\usepackage{amsmath,amssymb,amsfonts}
\usepackage{graphicx}
\usepackage{textcomp}
\usepackage{bm}
\usepackage{amsthm}
\usepackage{cleveref}
\usepackage{float}
\usepackage{tikz}
\usetikzlibrary{arrows.meta, calc, positioning, shapes.geometric, fit, circuits.ee.IEC, decorations.pathreplacing}
\usepackage{algorithm}
\usepackage{algpseudocode}
\usepackage{tabularx}
\usepackage{array}
\usepackage{booktabs}
\usepackage{multirow}
\usepackage{url}
\newcolumntype{Y}{>{\raggedright\arraybackslash}X}
\newcolumntype{C}[1]{>{\centering\arraybackslash}p{#1}}

\newcommand{\Ts}{T_{\mathrm{s}}}          
\newcommand{\Th}{T_{\mathrm{h}}}          
\newcommand{\Tu}{T_{\mathrm{u}}}          
\newcommand{\Tcp}{T_{\mathrm{cp}}}        
\newcommand{\fs}{f_{\mathrm{s}}}          
\newcommand{\fc}{f_{\mathrm{c}}}          
\newcommand{\Kact}{K_{\mathrm{a}}}        
\newcommand{\Kcp}{K_{\mathrm{cp}}}        
\newcommand{\Zone}{Z_{0}}                 
\newcommand{\Gs}{G_{\mathrm{s}}}          
\newcommand{\GJ}{G_{\mathrm{J}}}          
\newcommand{\BJ}{B_{\mathrm{J}}}          
\newcommand{\YJ}{Y_{\mathrm{J}}}          
\newcommand{\VJ}{V_{\mathrm{J}}}          
\newcommand{\Bc}{B_{\mathrm{c}}}          

\newtheorem{lemma}{Lemma}
\newtheorem{theorem}{Theorem}

\newtheorem{definition}{Definition}
\newtheorem{assumption}{Assumption}
\newtheorem{aim}{Aim}

\crefname{algorithm}{Algorithm}{Algorithms}
\Crefname{algorithm}{Algorithm}{Algorithms}
\crefname{proposition}{Proposition}{Propositions}
\Crefname{proposition}{Proposition}{Propositions}
\crefname{assumption}{Assumption}{Assumptions}
\Crefname{assumption}{Assumption}{Assumptions}
\crefname{aim}{Aim}{Aims}
\Crefname{aim}{Aim}{Aims}

\algrenewcommand\algorithmicrequire{\textbf{Input:}}
\algrenewcommand\algorithmicensure{\textbf{Output:}}

\begin{document}

\title{A Wideband Fully-Analog Multi-Antenna Transmitter}

\author{Nikola~Zlatanov
}

\maketitle

\begin{abstract}
We present a wideband fully-analog $N$-antenna transmitter which, in the idealized case, completely emulates the
functionality of the idealized wideband fully-digital transmitter employing orthogonal frequency-division multiplexing
(OFDM). Hence, in the idealized case, from the receivers' point of view, the two transmitters are
indistinguishable. The proposed fully-analog transmitter does not utilize any radio-frequency (RF) chains. Instead, a
single-tone source, via a single power amplifier (PA), feeds a tunable passive network composed of one tunable
reactance and one phase shifter per antenna branch, and a single tunable susceptance for the entire network. The data
in the proposed transmitter enter through its settings: the amplitude of the single-tone source, the $N$ reactances,
the $N$ phase shifts, and the single susceptance; in total $2N+2$ settings, which are all held fixed during one hold
interval, i.e., one OFDM sample interval or a fraction of it. Moreover, the settings are
given as simple closed-form expressions, thereby requiring $O(N)$ operations per hold interval. Finally, in the
idealized case, the passive network is lossless and presents its design load to the PA in every hold interval. Hence,
the entire power that the PA can deliver reaches the antennas. We numerically evaluate the proposed transmitter when losses and practical limitations are taken into account and compare it with the fully-digital transmitter.
The numerical examples show that, at the same supply power, the proposed fully-analog transmitter is able to transmit with several times more antennas than the fully-digital transmitter and thereby achieves a significant gain in the sum rate.
\end{abstract}


\section{Introduction}
\label{sec:introduction}

A fully-digital $N$-antenna transmitter employing orthogonal frequency-division
multiplexing (OFDM) synthesizes an arbitrary complex excitation at every antenna port and on
every subcarrier. It achieves this using $N$ complete radio-frequency (RF) chains, one per antenna, which requires $N$ pairs of
digital-to-analog converters (DACs), $N$ up-converters with local-oscillator distribution, and $N$
linear power amplifiers (PAs) backed off by the peak-to-average power ratio of the OFDM waveform. The
hardware complexity and the DC power of this transmitter grow with $N$.

In this paper, we present a wideband fully-analog transmitter which, in the idealized case, completely emulates the functionality of the idealized wideband fully-digital transmitter, in the sense that it also
synthesizes an arbitrary complex excitation at every antenna port and on
every subcarrier. Hence, in the idealized case, from the receivers' point of view, the two transmitters are indistinguishable.

The proposed fully-analog transmitter does not utilize any RF chains. Instead, a single-tone source,
via a single PA, feeds a tunable passive network composed of one tunable reactance and one phase shifter per antenna branch, and a single tunable susceptance for the entire network. The
data in the proposed transmitter enter through its \emph{settings}: the amplitude of the single-tone source, the $N$ reactances, the $N$ phase shifts, and the single susceptance; in total $2N+2$ settings, which are all held fixed during one \emph{hold interval}, i.e., one OFDM sample interval or a fraction of it. Moreover, the settings are given as simple closed-form expressions, thereby requiring $O(N)$ operations per hold interval. Finally, in the idealized case, the passive network is lossless and presents its design load to the PA in every hold interval. Hence, the entire power that the PA can deliver reaches the antennas.

In \cite{zlatanov2026narrowband} we proposed a fully-analog transmitter, but only for the narrowband case of one OFDM subcarrier. There, a passive binary
tree of tunable splitter cells, with one phase shifter per antenna, redistributes the signal from the source to the antennas and thereby emulates the functionality of a narrowband fully-digital transmitter.
Other narrowband transmitters without an RF chain per antenna have also been proposed; see \cite{li2021singlerf} for a survey.
Parasitic arrays, in which a single RF chain feeds one antenna and tunable reactive loads set the currents of the
neighboring antennas, synthesize only restricted sets of excitations, since an arbitrary excitation requires active
loads \cite{alrabadi2012singleRF,sedaghat2016load}. Metasurface-based transmitters, in which a tone
illuminates cells of which only the reflection phase is tunable, obtain an amplitude from a harmonic of a periodic
phase modulation \cite{tang2020mimo}. Load-modulated arrays, in which a single PA amplifies a tone of constant
envelope and tunable reactances at each antenna set its current, synthesize an arbitrary excitation
\cite{sedaghat2016load,sedaghat2016discrete}. However, their PA delivers a constant power, and the part of it that
exceeds the power of the excitation is dissipated, either in a resistor behind a circulator, with a PA that is matched
only in the limit of many antennas \cite{sedaghat2016load}, or in an auxiliary load that keeps the PA matched
\cite{sedaghat2016discrete}. For two antennas, this dissipation has been avoided with three tunable reactances per
antenna and an attenuator ahead of the PA \cite{hong2015loadmodulated}.
In \cite{gade2017oma,gade2019oe}, a single PA feeds an unmodulated carrier into a binary tree of splitter cells, each
composed of a power divider, two phase shifters and a hybrid coupler, with one further phase shifter per antenna. In
theory, this tree is lossless and matched, so that the entire power of the PA reaches the antennas. It therefore
synthesizes only excitations whose total power is constant; for an arbitrary excitation, either the excess power is
dissipated in a load, or the output power of the PA has to follow the total power of the excitation
\cite{gade2017oma}.

The above transmitters were proposed for the narrowband case. To synthesize an arbitrary excitation
on every subcarrier, a transmitter must either keep the RF chains or reconfigure its network within the OFDM
symbol, at a rate of at least the bandwidth of the signal. The existing wideband transmitters fall into these two groups.

The transmitters of the first group keep the RF chains and move only the precoder into an analog network that is
fixed during the coherence time of the channel: hybrid beamforming \cite{mendez2016hybrid}, dynamic metasurface antennas
\cite{shlezinger2021dma}, stacked intelligent metasurfaces \cite{an2023sim} and microwave linear analog computers
\cite{nerini2025analogI,nerini2025analogII,nerini2026milacs,wu2026milac,nerini2026physics}. These transmitters are
not fully analog, since RF chains still carry the modulated signals of the data streams. Moreover, they do not emulate
the wideband fully-digital transmitter, since their analog network is the same for all subcarriers, apart from
the dispersion of its elements \cite{vidalalegria2026wideband}. An arbitrary precoder on every subcarrier
requires, in addition, a digital precoder per subcarrier \cite{peng2026hybrid,peng2026frequency} and at least
$\min\{N,KU\}$ RF chains for $K$ subcarriers and $U$ users \cite{peng2026hybrid}. The transmitter of \cite{li2026wave}
removes the RF chains from this group: the data symbols are loaded onto a common carrier, a first stack of
metasurfaces performs the precoding, and a second stack, reconfigured at the sample rate, performs the
inverse Fourier transform and inserts the cyclic prefix. However, it only approximates the
fully-digital transmitter: the phases of its cells are found by iterative optimization, the number of cells per layer
grows with the number of subcarriers, and interference between the subcarriers remains.

The transmitters of the second group reconfigure their network within the OFDM symbol. With a parasitic array,
several streams of OFDM symbols can be transmitted with a single RF chain, which sets the total power and a common
phase of every sample, while reactive loads from a codebook set the excitation up to these two quantities
\cite{han2023espar}. The wanted excitation is thereby only approximated, with an error vector magnitude of 15.6\,\%
for a codebook of $2^{16}$ entries \cite{han2023espar}, which results in an error floor \cite{qiao2026detection},
and parasitic arrays are limited to a few closely spaced antennas \cite{sedaghat2016load,han2023espar}. With a
load-modulated array, OFDM signals have been simulated with switched loads, whose finite number of states limits the
signal-to-distortion ratio to 18\,dB for eight switches per antenna \cite{sedaghat2016discrete}. Moreover, as in the
narrowband case, the PA delivers the same power in every sample, whereas the total power of the $N$ antenna signals
varies from sample to sample. The difference is dissipated \cite{sedaghat2016discrete}, samples whose total power
exceeds the power of the PA are not reproduced, and both effects vanish only for a very large number of antennas
\cite{sedaghat2016load}.

Other transmitters of the second group reconfigure a network of phase shifters. In \cite{morsali2020wideband}, the samples of
any fully-digital precoder are reproduced at the sampling instants with two RF chains, which carry pulses, and
four phase shifters per antenna; a single RF chain suffices at the expense of bandwidth. In \cite{payami2021agile},
no RF chain is needed: a carrier feeds two phase shifters per antenna, whose outputs are combined, and, with ideal
phase shifters, any transmit signal can be produced. In both transmitters, however, the amplitude of an antenna
signal is obtained from the partial cancellation of two phase-shifted copies of the same signal. The carrier of
\cite{payami2021agile} must therefore supply every antenna with the power of the largest sample of all antenna
signals, and the excess power is dissipated in the combiners, which reduces the energy efficiency, as its authors
note. Moreover, a PA at every phase shifter and at every antenna is assumed in \cite{payami2021agile}, whereas the
PAs are not considered in \cite{morsali2020wideband}. In \cite{heidari2025phasemo},
a single RF chain, whose DAC runs at $V$ times the sample rate, and one fast phase shifter per antenna emulate a hybrid
transmitter with $V$ RF chains; one PA per antenna remains, and for $V<N$ the performance stays below that of the
fully-digital transmitter.

In summary, each of the above wideband transmitters either keeps RF chains, or synthesizes the wanted excitation only
approximately, or dissipates a part of the power that is fed to its network. In contrast, the transmitter
proposed in this paper has no RF chains and, in the idealized case, it synthesizes the excitation of the fully-digital
transmitter exactly, for any precoder, any number of streams and any constellation, while the entire power that
its PA can deliver reaches the antennas. Moreover, its settings are closed-form expressions, which need neither a
codebook nor an optimization. We note that the trees of \cite{zlatanov2026narrowband} and \cite{gade2017oma} would
also emulate the wideband fully-digital transmitter if they were reconfigured once per hold interval and if their sources
followed the total power of the samples. However, every antenna signal would then pass through $\log_2N$ splitter cells
and one phase shifter, as opposed to one reactance and one phase shifter in the proposed transmitter, which matters as
soon as the elements are lossy.

The contributions of this paper are the following.
\begin{itemize}
\item We define the class of fully-analog transmitters and two aims for it: the exact reproduction of the
antenna signals of the fully-digital transmitter (\Cref{aim:reproduction}), and the transfer of the entire power that
the PA can deliver to the antennas (\Cref{aim:power}).
\item We propose a transmitter with $2N+2$ settings: a single-tone source of tunable amplitude feeds, via a single
PA, a junction with $N$ branches, each with one tunable series reactance and one phase shifter, and the junction
carries one tunable susceptance.
\item We derive its settings in closed form and prove that, with ideal elements, they are the only settings that meet
both aims, and that they do so for every signal if and only if the branch resistance does not exceed the source
resistance of the PA.
\item We numerically evaluate the transmitter with lossy elements of finite range and a PA that saturates, for a bandwidth of
100\,MHz at a carrier frequency of 3.5\,GHz, 16 to 1024 antennas and 4 to 32 users. The numerical examples show that the proposed transmitter draws less supply power than a fully-digital
transmitter at low radiated power per antenna with reported components. As a result, at the same supply power, the proposed fully-analog transmitter is able to transmit with several times more antennas than the fully-digital transmitter and thereby achieves a significant gain in the sum rate.
\end{itemize}

\emph{Organization.} \Cref{sec:model} defines the signal of the fully-digital transmitter that is to be reproduced.
\Cref{sec:class} defines the class of fully-analog transmitters and the two aims.
\Cref{sec:transmitter} presents the proposed transmitter in its idealized form and states \Cref{thm:exact}, whose proof is
in Appendix~\ref{app:proof_thm1}. \Cref{sec:numerical} evaluates the proposed transmitter with lossy elements and
compares it with the fully-digital transmitter. \Cref{sec:conclusion} concludes the paper.

\emph{Notation.} Column vectors and matrices are bold;
subcarrier-domain quantities are denoted by $\bm s$ and time-domain samples by $\bm x$; $\|\cdot\|$ is
the Euclidean norm; $\Re$, $\Im$ and $\angle$ are the real part, the imaginary part and the argument
of a complex number; $\triangleq$ defines. Phasors are rms. The hold
interval is $\Th=\Ts/\nu$, where $\Ts$ is the sample interval and $\nu\ge1$ the oversampling factor of
the hold, and $q$ counts the hold intervals of a symbol. A quantity followed by $[q]$ takes a new
value in every hold interval, and a quantity without it does not change from one hold interval to
the next.

\section{System model: the signal to be reproduced}
\label{sec:model}

This section defines the signal that the proposed fully-analog transmitter must produce, which is the OFDM signal of the fully-digital transmitter with a DAC-based implementation.

\subsection{The fully-digital reference and its held waveform}
\label{subsec:ofdm_reference}

Consider an $N$-antenna fully-digital transmitter with a dedicated RF chain on each of its antennas. The transmitter produces OFDM waveforms at carrier frequency $\fc$ with subcarrier spacing $\Delta f$,
DFT size $K$, $\Kact<K$ active subcarriers and a cyclic prefix of $\Kcp$ samples. The sample rate is
$\fs=K\Delta f$, the sample interval is $\Ts=1/\fs$, and the useful symbol duration is
$\Tu=1/\Delta f=K\Ts$. One OFDM symbol occupies $K+\Kcp$ sample intervals. Subcarrier $k$ lies at the
offset $k\Delta f$ from the carrier, with the signed index $k\in\{-K/2,\dots,K/2-1\}$, and the set
$\mathcal K$ of the $\Kact$ active subcarriers is centered on the carrier. The signal therefore occupies
the band $|f|\le\chi\fs/2$ around the carrier, where $\chi\triangleq\Kact/K<1$ is the \emph{occupancy}.

Let  $\bm S[m]\triangleq[\bm s_{-K/2}[m],\dots,\bm s_{K/2-1}[m]]\in\mathbb{C}^{N\times K}$ denote the transmit matrix in the
 $m$-th OFDM symbol interval, where $\bm s_k[m]=[s_{1,k}[m],\dots,s_{N,k}[m]]^T$ is the excitation vector of the $N$ antennas on the $k$-th subcarrier. The paper places no restriction on the matrix $\bm S[m]$. For example, in a multi-user downlink to $U$
single-antenna users,
$\bm s_k[m]=\bm W_k\bm d_k[m]$, where $\bm W_k\in\mathbb{C}^{N\times U}$ and
$\bm d_k[m]\in\mathbb{C}^U$ are the precoder matrix and the vector of information symbols on subcarrier $k$, with no restriction on either $\bm W_k$ or
$\bm d_k[m]$, $\forall k,m$.

The ideal complex-envelope waveform of symbol $m$ at antenna $n$ is
\begin{equation}
x_n^{\mathrm{id}}(t)=\frac{1}{\sqrt K}\sum_{k\in\mathcal K}s_{n,k}[m]\,e^{j2\pi k\Delta f(t-\Tcp)},\qquad t\in[0,(K+\Kcp)\Ts),
\label{eq:ideal_waveform}
\end{equation}
where $s_{n,k}[m]$ is the $n$-th entry of $\bm s_k[m]$ and $\Tcp=\Kcp\Ts$. The waveform is periodic with
period $\Tu$, so its first $\Tcp$ seconds are the cyclic prefix.

No practical transmitter radiates \eqref{eq:ideal_waveform} itself. A practical fully-digital transmitter drives
per-antenna zero-order-hold DACs at the \emph{hold rate} $\nu\fs$, where the integer $\nu\ge1$ is the
oversampling factor of the DACs ($\nu=1$: DACs at the sample rate). The DACs are driven with the
samples of \eqref{eq:ideal_waveform} at the hold instants,
\begin{equation}
x_n[q]\triangleq x_n^{\mathrm{id}}(q\Th),\qquad\Th\triangleq\Ts/\nu,\qquad q=0,\dots,\nu(K+\Kcp)-1,
\label{eq:time_samples}
\end{equation}
which the OFDM modulator computes by an inverse DFT of size $\nu K$. Throughout, $q$ counts the hold
intervals $\mathcal I_q\triangleq[q\Th,(q+1)\Th)$ of the $m$-th OFDM symbol under consideration, and the index
$m$ is omitted where one symbol is considered.   The two DACs of
antenna $n$ produce the held waveform
\begin{equation}
x_n^{\mathrm{zoh}}(t)=\sum_{q}x_n[q]\,\Pi\left(\frac{t-q\Th}{\Th}\right),\qquad
\Pi(u)=\begin{cases}1,&0\le u<1,\\0,&\text{otherwise}.\end{cases}
\label{eq:zoh_waveform}
\end{equation}
The baseband signal \eqref{eq:zoh_waveform} is then up-converted to the carrier to obtain
\begin{equation}
x_n^{\mathrm{rf}}(t)=\sqrt2\,\Re\big\{x_n^{\mathrm{zoh}}(t)\,e^{j2\pi\fc t}\big\}
=\sqrt2\,\Re\big\{x_n[q]\,e^{j2\pi\fc t}\big\}\quad\text{for }t\in\mathcal I_q,
\label{eq:zoh_rf}
\end{equation}
which is then passed through the antenna's reconstruction (band-pass) filter and radiated. The PA of each
chain is taken as linear and is left out of the reference.
On every hold interval $q$, the signal in \eqref{eq:zoh_rf}  is a segment of a tone at $\fc$ with the constant phasor $x_n[q]$.

Being piecewise constant, \eqref{eq:zoh_waveform} differs from \eqref{eq:ideal_waveform} in two ways.
Within the band, its spectrum is that of \eqref{eq:ideal_waveform} weighted by the frequency response of the
hold pulse $\Pi(t/\Th)$. Outside the band, it carries images of the signal around the multiples of the hold rate, which
the reconstruction filter removes. Both differences are the standard behavior of the fully-digital DAC-based transmitter.

\subsection{The first aim and the per-interval target}
\label{subsec:target}

The first aim of the transmitter proposed in this paper is to reproduce $x_n^{\mathrm{rf}}(t)$ of
\eqref{eq:zoh_rf} exactly, for every antenna $n$ and every $t$, at the input of the reconstruction filter of antenna
$n$, which we call the \emph{synthesis port} of antenna $n$. With the same per-antenna
reconstruction filters as the reference, the radiated signals are then identical to those of the
fully-digital transmitter. The following lemma reduces this aim to a sequence of per-interval tasks.

\begin{lemma}[Per-interval reproduction]
\label{lem:equivalence}
If a transmitter produces, at its synthesis port $n$ and on every hold interval $\mathcal I_q$ of the
symbol, the tone segment $\sqrt2\,\Re\{x_n[q]e^{j2\pi\fc t}\}$, $t\in\mathcal I_q$, then it reproduces
$x_n^{\mathrm{rf}}(t)$ exactly for all $t$.
\end{lemma}
\begin{IEEEproof}
By \eqref{eq:zoh_rf}, $x_n^{\mathrm{rf}}(t)$ is the concatenation of these segments over the hold
intervals, so equality on every interval is equality at every $t$.
\end{IEEEproof}

\Cref{lem:equivalence} turns the signal generation into a statement about the complex amplitude of one carrier. On
the hold interval $\mathcal I_q$, the signal required at synthesis port $n$ is, by \eqref{eq:zoh_rf}, the
sinusoid
\begin{equation}
\sqrt2\,\Re\{x_n[q]e^{j2\pi\fc t}\}=\sqrt2\,|x_n[q]|\cos\big(2\pi\fc t+\angle x_n[q]\big),\qquad t\in\mathcal I_q,
\label{eq:tone_segment}
\end{equation}
which is a single tone at the carrier frequency $\fc$ with a magnitude $|x_n[q]|$ and a phase $\angle x_n[q]$ that are constant over the
interval $\mathcal I_q$. The sample $x_n[q]$ of \eqref{eq:time_samples} is thus the \emph{complex amplitude} (phasor)
that the carrier must have at port $n$ during $\mathcal I_q$.
The $N$ complex amplitudes at the $N$ synthesis ports during interval $\mathcal I_q$ form the \emph{per-interval target vector}
\begin{equation}
\bm x[q]\triangleq[x_1[q],\dots,x_N[q]]^T\in\mathbb C^N,
\label{eq:target}
\end{equation}
where $x_n[q]$ is given by \eqref{eq:time_samples}. Hence, a
transmitter that has a single-tone carrier at its disposal must, once per hold interval $\mathcal I_q$, give that carrier
the complex amplitude $x_n[q]$ at synthesis port $n$, for $n=1,\dots,N$, hold the $N$ complex amplitudes in $\bm x[q]$ for the
duration of the interval $\mathcal I_q$, and switch to the next target vector  $\bm x[q+1]$ at the boundary between $\mathcal I_q$ and $\mathcal I_{q+1}$. Consequently, it needs neither the
subcarriers nor the waveform \eqref{eq:ideal_waveform}, only the sequence of vectors $\bm x[q]$, which
the OFDM modulator delivers.

\section{Fully-analog transmitters: the class and the two aims}
\label{sec:class}

This section defines a broader class of transmitters to which the proposed transmitter belongs.

\begin{definition}[The class of fully-analog transmitters]
\label{def:fully_analog}
The class of fully-analog transmitters consists of the transmitters with (i)~a source of a single tone at $\fc$ whose
amplitude $A[q]$ is either constant or set once per hold interval; (ii)~one PA; (iii)~a passive network
with one input port, $N$ output ports (the synthesis ports) and tunable elements with $M$ real-valued settings, which are
piecewise constant over the hold intervals and take the values $\bm\varphi[q]\in\mathbb R^M$
on $\mathcal I_q$; and (iv)~$N$ per-antenna reconstruction filters and antennas. The data enter the
transmitter only through the settings $(A[q],\bm\varphi[q])$, computed by a digital controller
from the per-interval targets $\bm x[q]$.
\end{definition}

\begin{figure}[t]
\centering
\begin{tikzpicture}[>=Latex, node distance=6mm and 8mm,
  blk/.style={draw, rounded corners=1pt, align=center, minimum height=9mm, inner sep=3pt, font=\small},
  bpf/.style={draw, rounded corners=1pt, align=center, minimum height=6mm, minimum width=10mm, inner sep=2pt, font=\small}]
\node[blk] (src) {tone\\$A[q]$};
\node[blk, right=of src] (pa) {PA};
\node[blk, right=14mm of pa, minimum width=32mm, minimum height=34mm] (net) {passive network\\$M$ settings\\$\bm\varphi[q]$};
\foreach \k/\dy/\lab in {1/12mm/1, 2/4mm/2, 3/-12mm/N} {
  \coordinate (o\k) at ([yshift=\dy]net.east);
  \node[bpf, right=24mm of o\k] (b\k) {BPF};
  \draw[->] (o\k) -- node[above, font=\footnotesize]{$\hat x_{\lab}[q]$} (b\k);
  \draw (b\k.east) -- ++(3mm,0) coordinate (a\k);
  \draw (a\k) -- ++(0,2.2mm);
  \draw ([yshift=2.2mm]a\k) -- ++(-1.7mm,2.8mm) -- ++(3.4mm,0) -- cycle;
}
\node at ($(o2)!0.5!(b2.west)+(0,-6.5mm)$) {$\vdots$};
\node at ($(b2)+(0,-6.5mm)$) {$\vdots$};
\node[font=\footnotesize, below=0.5mm of $(o3)!0.5!(b3.west)$] {synthesis ports};
\draw[->] (src) -- (pa); \draw[->] (pa) -- node[above,font=\footnotesize]{$P_{\mathrm{out}}[q]$} (net);
\node[blk, below=of net, dashed] (ctrl) {digital controller: $\bm x[q]\mapsto(A[q],\bm\varphi[q])$ once per $\Th$};
\draw[->, dashed] (ctrl) -- (net); \draw[->, dashed] (ctrl.west) -| (src);
\end{tikzpicture}
\caption{The class of fully-analog transmitters (\Cref{def:fully_analog}): one tone of amplitude $A[q]$
(constant, or updated per hold interval), one PA, a passive network with $M$ real-valued settings updated once
per hold interval and $N$ outputs, the synthesis ports, and per-antenna reconstruction filters, which
are band-pass filters (BPFs). The target phasors are defined at the synthesis ports, the inputs of the
filters.}
\label{fig:generic}
\end{figure}
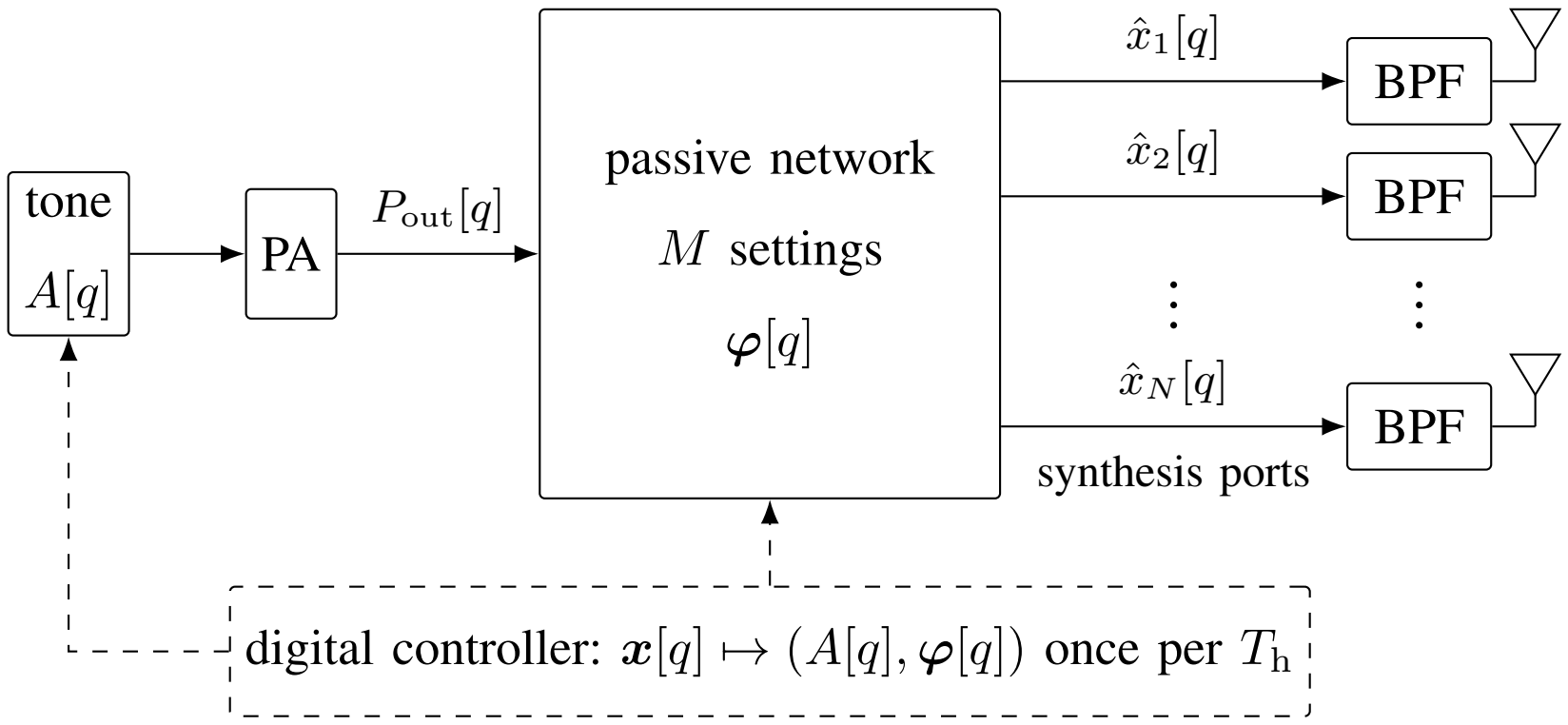

The class of transmitters defined by \Cref{def:fully_analog} is illustrated in \Cref{fig:generic}. The settings are updated once per hold interval because the
bandwidth of the signal can only come from them; with settings re-set once per
OFDM symbol, the transmitter synthesizes only one subcarrier. By the sampling theorem for the complex envelope, an OFDM signal
of bandwidth $\chi\fs$ with an arbitrary transmit matrix requires settings that change at least
$\chi\fs$ times per second, and the hold rate $\nu\fs\ge\fs>\chi\fs$
satisfies this.

We adopt the following assumption.
\begin{assumption}[Steady state]
\label{ass:steady}
After each change of its settings, the passive network of \Cref{def:fully_analog} settles within a time that
is short compared with $\Th$ and that can therefore be neglected. As a result, during each hold interval, the passive network is
a linear time-invariant network in steady state and  every signal in it is a tone segment with a
constant phasor.
\end{assumption}

Under \Cref{ass:steady} the phasor description of \Cref{subsec:target} applies to every hold interval:
in interval $q$ the transmitter is described by the vector $\hat{\bm x}[q]$ of the phasors that it
delivers to its synthesis ports. \Cref{ass:steady} is adopted to present the proposed transmitter in its idealized form; \Cref{subsec:num_limits} estimates the effect of a finite settling time.

Two powers describe a member of the class in interval $q$. The \emph{available power}
$P_{\mathrm{out}}[q]$ is the largest power that the PA can deliver in interval $q$; it depends only on
the PA and its drive. The \emph{delivered power} $\|\hat{\bm x}[q]\|^2$ is the power that reaches the
synthesis ports. Their ratio,
\begin{equation}
g^2[q]\triangleq\frac{\|\hat{\bm x}[q]\|^2}{P_{\mathrm{out}}[q]} \leq 1,
\label{eq:transfer}
\end{equation}
is the \emph{power transfer} of the passive network in interval $q$. It does not exceed one because the
network is passive and, by \Cref{ass:steady}, carries no energy from one hold interval to the next.

With these quantities, we define two aims of the  transmitter we are about to present.

\begin{aim}[Reproduction]
\label{aim:reproduction}
In every hold interval $q$, the transmitter delivers the target to its synthesis ports:
$\hat{\bm x}[q]=\bm x[q]$, where $\bm x[q]$ is the target vector in \eqref{eq:target}.
\end{aim}

\begin{aim}[Maximum power transfer]
\label{aim:power}
In every hold interval $q$, the entire power that the PA can deliver reaches the synthesis ports:
$\|\hat{\bm x}[q]\|^2=P_{\mathrm{out}}[q]$, i.e., $g^2[q]=1$.
\end{aim}

\Cref{aim:reproduction} is the reproduction of \Cref{lem:equivalence}, i.e., the reproduction of the signal of the fully-digital transmitter. \Cref{aim:power} deals with the efficiency of this reproduction: none of the power
that the PA can deliver is lost on its way to the synthesis ports. The network neither dissipates power
nor draws less than the PA can deliver. When both aims are met, $P_{\mathrm{out}}[q]=\|\bm x[q]\|^2$, i.e., in
every hold interval the available power of the PA equals the total power of the $N$ antenna signals, which we
call the \emph{sample power}.

\section{The proposed transmitter}
\label{sec:transmitter}

We now present the proposed transmitter: we describe its architecture, give the circuit model and derive its settings so that the transmitter meets both aims, in every hold interval and for every target.

The idea behind the proposed fully-analog transmitter is simple: in each hold interval, the source and PA generate sufficient AC current (i.e., the tone at the carrier) to be inputted into the passive network, which then redistributes it among its output ports so that the current at each output port has the desired amplitude and phase, which is then delivered to the antenna ports to be radiated as electromagnetic waves. How this idea is turned into a workable transmitter is explained in the following.

\subsection{Architecture}
\label{subsec:architecture}

\begin{figure}[t]
\centering
\begin{tikzpicture}[>=Latex, font=\small,
  blk/.style={draw, rounded corners=1pt, align=center, minimum height=7mm, inner sep=2pt},
  tnr/.style={draw, minimum width=14mm, minimum height=7mm, inner sep=1pt, align=center},
  phs/.style={draw, rounded corners=1pt, minimum width=15mm, minimum height=7mm, inner sep=1pt, align=center},
  ctrl/.style={draw, dashed, rounded corners=1pt, align=center, inner sep=3pt, font=\footnotesize},
  glab/.style={font=\footnotesize, text=gray!90!black},
  sig/.style={font=\footnotesize},
  ant/.style={isosceles triangle, draw, shape border rotate=90, isosceles triangle apex angle=50, minimum height=4mm, inner sep=0pt}]
\node[blk] (src) at (0,0) {tone\\$A[q]$};
\node[blk, right=3mm of src] (pa) {PA};
\node[blk, right=3mm of pa] (mn) {matching\\network};
\coordinate (T) at ($(mn.east)+(17mm,0)$);
\coordinate (J) at ($(T)+(10mm,0)$);
\draw[->] (src) -- (pa); \draw[->] (pa) -- (mn);
\draw (mn) -- node[above, sig, pos=0.5]{$I_{\mathrm s}[q],\,\Gs$} (T) -- (J);
\fill (J) circle (1.3pt); \node[sig, anchor=south east] at ($(J)+(-0.2mm,0.5mm)$) {J};
\node[sig, anchor=north east] at ($(J)+(-0.4mm,-0.7mm)$) {$\VJ[q]$};
\fill (T) circle (1.0pt);
\node[tnr, anchor=north] (cmp) at ($(T)+(0,-11.5mm)$) {$j\Bc[q]$};
\draw (T) -- (cmp.north);
\node[glab, anchor=east] at ($(cmp.west)+(-1mm,0)$) {compensation};
\foreach \y/\n in {15mm/1, 0mm/n, -15mm/N} {
  \coordinate (a) at ($(J)+(4mm,\y)$);
  \coordinate (b) at ($(a)+(9mm,0)$);
  \draw (J) -- (a) -- (b);
  \node[sig, above=-0.3mm] at ($(a)!0.5!(b)$) {$I_{\n}[q]$};
  \node[tnr, right=0mm of b] (v\n) {$jX_{\n}[q]$};
  \node[phs, right=6mm of v\n] (p\n) {$e^{j\vartheta_{\n}[q]}$};
  \node[blk, right=14.5mm of p\n] (f\n) {BPF};
  \node[ant, right=3mm of f\n] (an\n) {};
  \draw (v\n) -- (p\n); \draw (p\n) -- node[above=-0.3mm, sig, pos=0.5]{$\hat x_{\n}[q]$} (f\n); \draw (f\n) -- (an\n);
}
\node at ($(v1)!0.5!(vn)$) {$\vdots$}; \node at ($(vn)!0.5!(vN)$) {$\vdots$};
\node at ($(p1)!0.5!(pn)$) {$\vdots$}; \node at ($(pn)!0.5!(pN)$) {$\vdots$};
\draw[decorate, decoration={brace, amplitude=4pt}] ($(p1.north west)+(0,4mm)$) -- ($(an1.north east |- p1.north)+(0,4mm)$)
  node[midway, above=5pt, sig, align=center] {matched chain: one resistance $\Zone$,\\as the reactance sees it};
\coordinate (lab) at ($(vN.south)+(0,-4mm)$);
\node[ctrl, anchor=north] (ctr) at ($(pn.south |- lab)+(-6mm,-1mm)$)
  {digital controller, once per $\Th$: $\bm x[q]\mapsto X_n[q],\,\vartheta_n[q],\,\Bc[q],\,A[q]$ (\Cref{alg:ideal})};
\draw[->, dashed] (ctr.north -| vN) -- (vN.south);
\draw[->, dashed] (ctr.north -| pN) -- (pN.south);
\draw[->, dashed] (ctr.north -| cmp) -- (cmp.south);
\draw[->, dashed] (ctr.west) -| (src.south);
\end{tikzpicture}
\caption{The proposed transmitter. One PA feeds the junction~J, at which the current divides among the
$N$ branches. The $2N+2$ settings are the reactances $X_n[q]$, the phases $\vartheta_n[q]$ of the phase shifters,
the compensation $\Bc[q]$ and the amplitude $A[q]$ of the tone, and the
controller sets them once per hold interval. BPF: band-pass filter.}
\label{fig:splitter}
\end{figure}
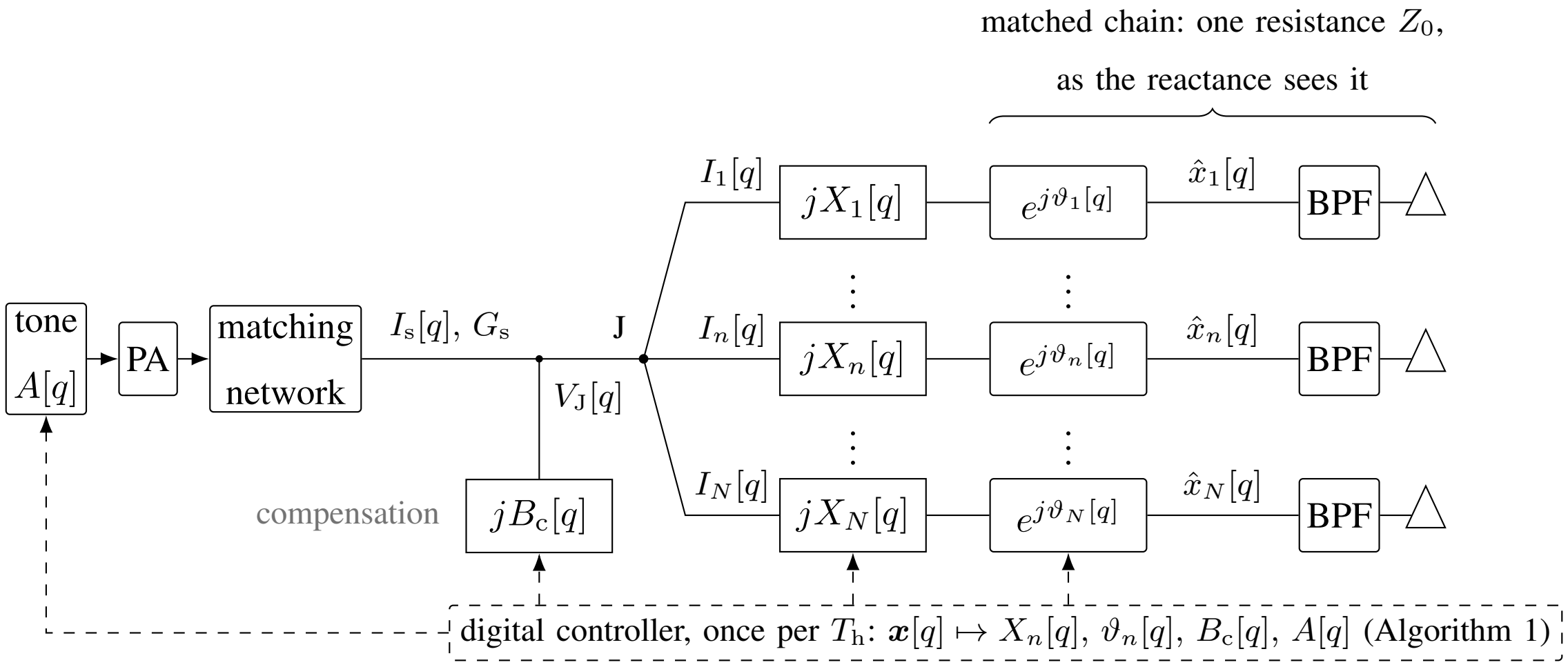

The architecture of the proposed fully-analog transmitter is shown in \Cref{fig:splitter}. A source delivers a single-tone current at the carrier frequency $\fc$, whose
amplitude $A[q]$ is fixed during the entire hold interval $\mathcal I_q$. Since the source cannot deliver enough power by itself, one PA amplifies the source's tone in order to deliver enough power for the entire array.  A PA delivers its
rated power into one load, its \emph{design load}. We place a fixed matching network to transform the design
load of the PA into a fixed conductance $\Gs$ at a single node, the \emph{junction}~J. At the junction~J the current divides
among $N$ branches, one per antenna. Branch $n$ consists of a tunable capacitive reactance $jX_n[q]$, $X_n[q]\le0$, in series
with a phase shifter $e^{j\vartheta_n[q]}$, a BPF, and the $n$-th antenna. The reactance $jX_n[q]$ sees the rest of the branch (phase shifter, BPF and
antenna) as a resistance $\Zone$, the \emph{branch resistance}.
The current at the junction~J divides among the branches in proportion to their admittances, since all of them share the
voltage of the junction. The reactance $jX_n[q]$, in series with the fixed branch resistance $\Zone$, lowers the magnitude of the
admittance of the branch without dissipating power. Hence, the $N$ tunable reactances $jX_1[q],\dots,jX_N[q]$ can be set such
that the branch currents $I_1[q],\dots,I_N[q]$ have the magnitudes that the target requires relative to one another, and the
amplitude $A[q]$ of the tone scales all of them together. However, the reactances $jX_1[q],\dots,jX_N[q]$ leave
two side effects: a susceptance at the junction and a phase of the branch current.
A tunable susceptance $j\Bc[q]$, the \emph{compensation}, is placed between the junction and ground to cancel out the overall
susceptance of the branches, so that the susceptance at the junction~J is zero. On the other hand, the branch phase shifter cancels
out the undesired phase of the branch current and sets the phase of the target at its output, the synthesis port of the branch.
Finally, the BPF filters out undesired frequencies, i.e., the images of the held waveform, before the signal of the branch reaches
the $n$-th antenna to be radiated as an electromagnetic wave.

In terms of microwave circuits, the network from the junction to the filters belongs to the reactive (non-isolated) $N$-way
power dividers \cite{pozar2012}: it is a \emph{reactive splitter} whose division ratios are set electronically, followed by one
phase shifter per branch.

The data enter the transmitter only through its $2N+2$ \emph{settings}: the $N$ reactances, $X_1[q],\dots,X_N[q]$, the $N$
phases, $\vartheta_1[q],\dots,\vartheta_N[q]$, of the $N$ phase shifters, the compensation, $\Bc[q]$, and the amplitude $A[q]$ of the tone. A digital controller, the only digital
element of the transmitter, computes the settings from the target $\bm x[q]$ and applies them to the tunable elements once per hold
interval, i.e., $\nu\fs$ times per second.

\subsection{Circuit model}
\label{subsec:circuit_model}

We now present and analyze the circuit model of the transmitter. To this end, we assume ideal elements.

\emph{Ideal elements.}   The passive elements are lossless, every tunable element takes every value of its range,
and every branch is matched behind its reactance, from the phase shifter to the antenna, also for the images of the held waveform. Seen from
the junction~J, the PA with its matching network is a Norton source, i.e., a current source
$I_{\mathrm s}[q]$ in parallel with a fixed conductance $\Gs$. The amplitude of the source current has no limit, and its phase is assumed zero for
notational simplicity. The branches are coupled only at the junction, which is a single
node (in the circuit-theoretic sense), and the antennas are not coupled. We refer to the transmitter with these elements as the \emph{ideal transmitter}.
\Cref{sec:numerical} evaluates the transmitter with lossy
elements of finite range and a PA that saturates.

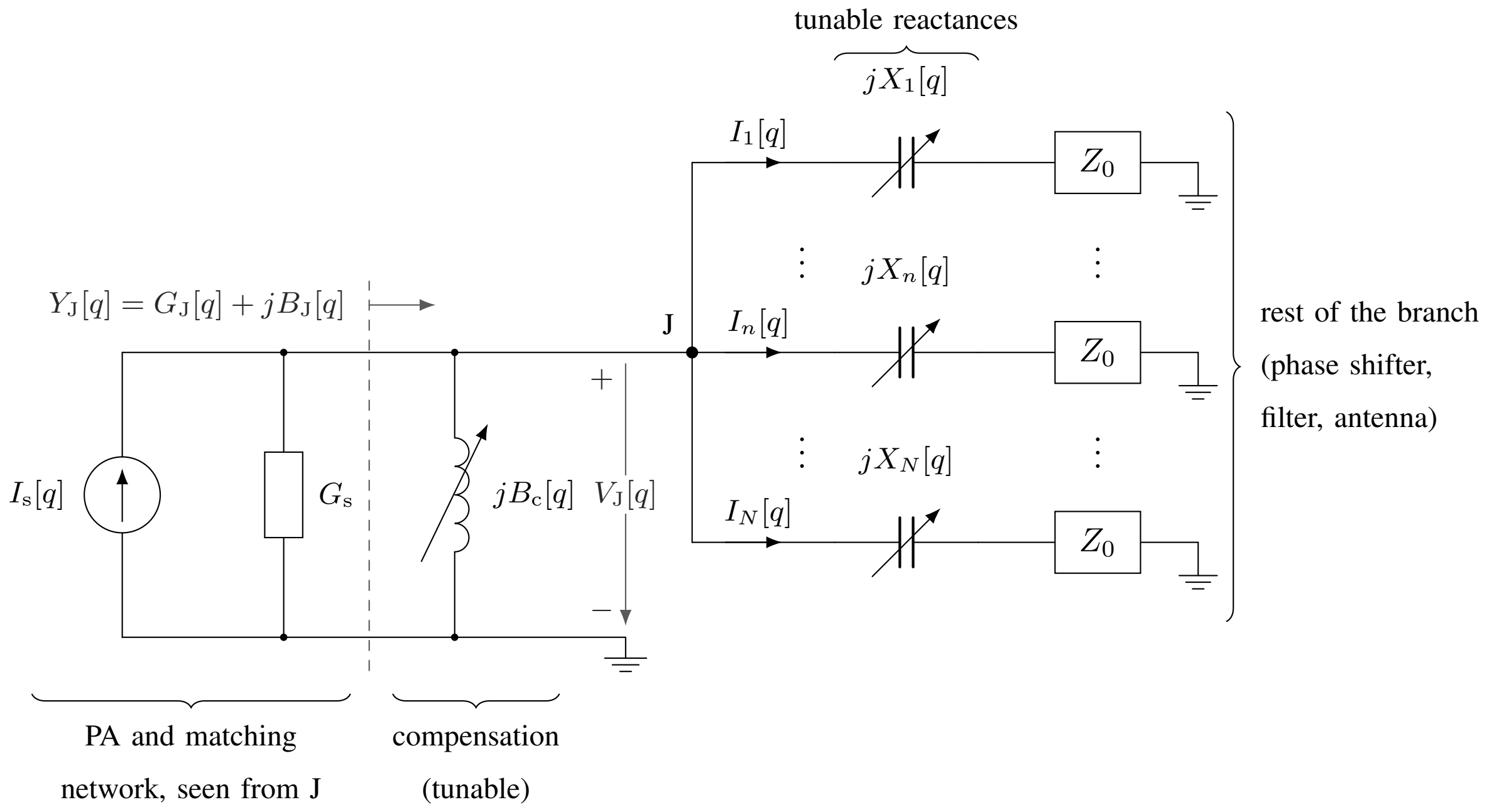
\begin{figure}[t]
\centering
\begin{tikzpicture}[>=Latex, font=\small, line cap=round,
  box/.style={draw, minimum height=6.5mm, inner sep=2.5pt, fill=white},
  lab/.style={font=\footnotesize}]
\draw (0,0) -- (5.3,0);
\draw (5.3,0) -- (5.3,-0.22); \draw (5.08,-0.22) -- (5.52,-0.22); \draw (5.16,-0.29) -- (5.44,-0.29); \draw (5.24,-0.36) -- (5.36,-0.36);
\draw (0,0) -- (0,1.1); \draw (0,1.5) circle (4mm); \draw (0,1.9) -- (0,3);
\draw[->] (0,1.22) -- (0,1.78);
\node[left=4.5mm, lab] at (0,1.5) {$I_{\mathrm s}[q]$};
\draw (1.7,0) -- (1.7,1.05); \draw (1.5,1.05) rectangle (1.9,1.95); \draw (1.7,1.95) -- (1.7,3);
\node[right=2.2mm, lab] at (1.7,1.5) {$\Gs$};
\draw (3.5,0) -- (3.5,0.9)
  arc[start angle=-90,end angle=90,radius=1.5mm] arc[start angle=-90,end angle=90,radius=1.5mm]
  arc[start angle=-90,end angle=90,radius=1.5mm] arc[start angle=-90,end angle=90,radius=1.5mm] -- (3.5,3);
\node[right=2.6mm, lab] at (3.5,1.5) {$j\Bc[q]$};
\draw[->, thin] (3.15,0.8) -- (3.85,2.25);
\draw (0,3) -- (6.0,3);
\fill (1.7,3) circle (1.1pt); \fill (3.5,3) circle (1.1pt); \fill (1.7,0) circle (1.1pt); \fill (3.5,0) circle (1.1pt);
\fill (6.0,3) circle (1.8pt);
\node[above left=0.4mm and 0.4mm, lab] at (6.0,3) {J};
\draw[->, gray!70!black, thin] (5.3,2.88) -- (5.3,0.12);
\node[lab, gray!30!black, fill=white, inner sep=1.2pt] at (5.3,1.5) {$\VJ[q]$};
\node[lab, gray!30!black] at (5.05,2.72) {$+$};
\node[lab, gray!30!black] at (5.05,0.28) {$-$};
\draw[dashed, gray!70!black] (2.6,-0.35) -- (2.6,3.75);
\draw[->, gray!70!black] (2.6,3.5) -- (3.3,3.5);
\node[lab, gray!30!black, anchor=east] at (2.5,3.5) {$\YJ[q]=\GJ[q]+j\BJ[q]$};
\draw (6.0,5.0) -- (6.0,1.0);
\foreach \y/\n in {5.0/1, 3.0/n, 1.0/N} {
  \draw (6.0,\y) -- (7.5,\y);
  \draw[->] (6.35,\y) -- (6.95,\y);
  \node[above, lab] at (6.7,\y) {$I_{\n}[q]$};
  \node[box, draw=none, fill=none, anchor=west, minimum width=15mm] (x\n) at (7.5,\y) {};
  \draw (x\n.west) -- ($(x\n.center)+(-0.7mm,0)$) ($(x\n.center)+(0.7mm,0)$) -- (x\n.east);
  \draw[line width=0.8pt] ($(x\n.center)+(-0.7mm,-2.6mm)$) -- ($(x\n.center)+(-0.7mm,2.6mm)$)
                          ($(x\n.center)+(0.7mm,-2.6mm)$) -- ($(x\n.center)+(0.7mm,2.6mm)$);
  \draw[->, thin] ($(x\n.center)+(-3.6mm,-3.6mm)$) -- ($(x\n.center)+(3.6mm,3.6mm)$);
  \node[lab, anchor=south] at ($(x\n.north)+(0,2.2mm)$) {$jX_{\n}[q]$};
  \node[box, anchor=west, minimum width=9mm] (z\n) at ($(x\n.east)+(8mm,0)$) {$\Zone$};
  \draw (x\n.east) -- (z\n.west);
  \draw (z\n.east) -- ++(6mm,0) coordinate (g\n) -- ++(0,-3.5mm) coordinate (gg\n);
  \draw ($(gg\n)+(-2mm,0)$) -- ($(gg\n)+(2mm,0)$); \draw ($(gg\n)+(-1.3mm,-0.7mm)$) -- ($(gg\n)+(1.3mm,-0.7mm)$);
  \draw ($(gg\n)+(-0.6mm,-1.4mm)$) -- ($(gg\n)+(0.6mm,-1.4mm)$);
}
\node at ($(x1)!0.5!(xn)+(-11mm,0.5mm)$) {$\vdots$}; \node at ($(xn)!0.5!(xN)+(-11mm,0.5mm)$) {$\vdots$};
\node at ($(z1)!0.5!(zn)+(0,0.5mm)$) {$\vdots$}; \node at ($(zn)!0.5!(zN)+(0,0.5mm)$) {$\vdots$};
\draw[decorate, decoration={brace, mirror, amplitude=4pt}] (-0.95,-0.6) -- (2.4,-0.6)
  node[midway, below=5pt, lab, align=center] {PA and matching\\network, seen from J};
\draw[decorate, decoration={brace, mirror, amplitude=4pt}] (2.85,-0.6) -- (4.6,-0.6)
  node[midway, below=5pt, lab, align=center] {compensation\\(tunable)};
\draw[decorate, decoration={brace, amplitude=4pt}] ($(x1.north west)+(0,7.5mm)$) -- ($(x1.north east)+(0,7.5mm)$)
  node[midway, above=5pt, lab] {tunable reactances};
\draw[decorate, decoration={brace, amplitude=4pt}] ($(z1.north east)+(9mm,2mm)$) -- ($(zN.south east)+(9mm,-5mm)$)
  node[midway, right=6pt, lab, align=left] {rest of the branch\\(phase shifter,\\filter, antenna)};
\end{tikzpicture}
\caption{Equivalent circuit of the ideal transmitter at the carrier within hold interval $q$: the
Norton source $(I_{\mathrm s}[q],\Gs)$, the compensation $j\Bc[q]$ and the $N$ branches, each a
reactance $jX_n[q]$ in series with the branch resistance $\Zone$. The source sees the admittance
$\YJ[q]$, which is the load of the PA.}
\label{fig:circuit}
\end{figure}

With these ideal elements, and with every signal within a hold interval a phasor at $\fc$
(\Cref{ass:steady}), the proposed transmitter has the equivalent circuit of \Cref{fig:circuit}. 

The compensation in \Cref{fig:circuit} is an inductive susceptance $j\Bc[q]$, $\Bc[q]\le0$, and, being a susceptance, it does
not waste power. It can be achieved, for example, by a
fixed inductor in parallel with a tunable capacitor.

Behind its reactance $jX_n[q]$, branch $n$ is matched, so the reactance sees the rest of the branch (phase shifter, BPF and antenna)
as the branch resistance $\Zone$. This resistance is not an added element, and the power that it takes is the power that
the branch delivers to its synthesis port. Seen from the junction~J, branch $n$ is the series connection of the reactance and the
branch resistance, with the admittance
\begin{equation}
Y_n[q]=\frac{1}{\Zone+jX_n[q]}.
\label{eq:Yn}
\end{equation}
Hence, the phase by which its current leads the voltage at the junction is given by
\begin{equation}
\phi_n[q]\triangleq\angle Y_n[q]=\arctan\frac{|X_n[q]|}{\Zone}.
\label{eq:phin}
\end{equation} 
The conductance and susceptance of the branch    are given by
\begin{align}
G_n[q]\triangleq\Re Y_n[q] =\frac{\Zone}{\Zone^2+X_n^2[q]}, \label{eq:Gn}\\
B_n[q]\triangleq\Im Y_n[q] =-\frac{X_n[q]}{\Zone^2+X_n^2[q]}.\label{eq:Bn}
\end{align} 
The conductance is largest, $1/\Zone$, for $X_n[q]=0$, and it falls to zero as the magnitude of the
reactance grows. On the other hand, since the reactance is capacitive, $X_n[q]\le0$,   the susceptance of the branch, $B_n[q]$, is non-negative, i.e., $B_n[q]\geq 0$.

At the junction~J, the source, the compensation and the $N$ branches meet, and all of them share
the \emph{junction voltage} $\VJ[q]$. The source sees the compensation and the branches as an admittance
$\YJ[q]$ in parallel with its conductance $\Gs$. The admittance $\YJ[q]$ is given by
\begin{equation}
\YJ[q]\triangleq j\Bc[q]+\sum_{n=1}^{N}Y_n[q]=\GJ[q]+j\BJ[q],
\label{eq:YJ}
\end{equation}
where
\begin{align}
\GJ[q]&= \Re \YJ[q]= \sum_{n=1}^{N}\Re Y_n[q]= \sum_{n=1}^{N} G_n[q],
\label{eq:GJ}\\
\BJ[q]&= \Im \YJ[q]= \Bc[q]+ \sum_{n=1}^{N}\Im Y_n[q]= \Bc[q]+ \sum_{n=1}^{N} B_n[q],
\label{eq:BJ}
\end{align}
with $G_n[q]$ and $B_n[q]$ given by \eqref{eq:Gn} and \eqref{eq:Bn}, respectively. By Kirchhoff's current law,
the junction voltage is given by
\begin{equation}
\VJ[q]=\frac{I_{\mathrm s}[q]}{\Gs+\YJ[q]}.
\label{eq:VJ}
\end{equation}

\subsection{Delivered phasors at the synthesis ports and power transfer}

We now use the circuit model to obtain the phasor delivered to synthesis port $n$ and the power transfer from the source to the synthesis ports.

Branch $n$ carries the current $I_n[q]=Y_n[q]\,\VJ[q]$ into the resistance $\Zone$, i.e., the
power-normalized phasor $\sqrt{\Zone}\,I_n[q]$, and its phase shifter multiplies this phasor by
$e^{j\vartheta_n[q]}$. The branch thus delivers to its synthesis port the phasor
\begin{equation}
\hat x_n[q]=\sqrt{\Zone}\;I_n[q]\,e^{j\vartheta_n[q]}.
\label{eq:arm_wave_1}
\end{equation}
Using  $I_n[q]=Y_n[q]\,\VJ[q]$, $|Y_n[q]|^2=1/(\Zone^2+X_n^2[q])=G_n[q]/\Zone$ from \eqref{eq:Yn} and \eqref{eq:Gn}, and $\angle Y_n[q]=\phi_n[q]$ from \eqref{eq:phin}, the phasor in \eqref{eq:arm_wave_1} can be written equivalently  as
\begin{equation}
\hat x_n[q]=\sqrt{G_n[q]}\;\VJ[q]\,e^{j(\phi_n[q]+\vartheta_n[q])},
\label{eq:arm_wave}
\end{equation}
which is the junction voltage, shared by all branches, times the complex factor set by the branch, $\sqrt{G_n[q]}\,e^{j(\phi_n[q]+\vartheta_n[q])}$.  

The available power of the PA, i.e., the maximum power that the source can deliver (into a load equal to $\Gs$), is given by
\begin{equation}
P_{\mathrm{out}}[q]=\frac{|I_{\mathrm s}[q]|^2}{4\Gs}.
\label{eq:norton}
\end{equation}
On the other hand, seen from the passive network, the PA is a current source $I_{\mathrm s}[q]$ in parallel with a conductance $\Gs$, connected to the admittance $\YJ[q]$ given by \eqref{eq:YJ}. The source
current divides between $\Gs$ and the admittance $\YJ[q]$, which share the voltage $\VJ[q]$. Hence, the power taken by the admittance $\YJ[q]$ and pushed towards the synthesis ports, i.e., the power the branches take from the junction~J, is given by 
\begin{align}
\|\hat{\bm x}[q]\|^2&=|\VJ[q]|^2 \GJ[q] =\frac{|I_{\mathrm s}[q]|^2\,\GJ[q]}{|\Gs+\YJ[q]|^2}
\nonumber\\
&=\underbrace{\frac{|I_{\mathrm s}[q]|^2}{4\Gs}}_{P_{\mathrm{out}}[q]}\cdot\underbrace{\frac{4\Gs\,\GJ[q]}{(\Gs+\GJ[q])^2+\BJ^2[q]}}_{g^2[q]},
\label{eq:mpt}
\end{align}
where the last equality is obtained by  multiplying and dividing by $4\Gs$ and using \eqref{eq:YJ}. In \eqref{eq:mpt},   $P_{\mathrm{out}}[q]$ is the available power of the PA and $g^2[q]$ is the fraction of this power that the
admittance $\YJ[q]$ accepts to pass through, i.e., that reaches the synthesis ports.

Combining \eqref{eq:norton} and \eqref{eq:mpt}, the power transfer
\eqref{eq:transfer} of the passive network is
\begin{equation}
g^2[q]=\frac{4\Gs\,\GJ[q]}{(\Gs+\GJ[q])^2+\BJ^2[q]}\ \le\ 1,
\label{eq:scale}
\end{equation}
with equality if and only if $\GJ[q]=\Gs$ and $\BJ[q]=0$, i.e., if and only if $\YJ[q]=\Gs$: the
junction presents to the PA its design load; otherwise the branches take from the junction less power than what the PA can provide.

\subsection{Setting the tunable elements to meet both aims}
\label{subsec:rule}

We now derive the settings that achieve \Cref{aim:reproduction,aim:power}. Let $\|\bm x[q]\|>0$.

By \eqref{eq:scale}, \Cref{aim:power} holds if and only if
\begin{equation}
\GJ[q]=\Gs,\qquad\BJ[q]=0, 
\label{eq:aim2_conditions}
\end{equation}
i.e., if the junction presents to the PA its design load, and does so in every hold interval. Under the
Norton model this is the condition of maximum power transfer. 

By \eqref{eq:arm_wave}, \Cref{aim:reproduction} holds if and
only if
\begin{equation}
\sqrt{G_n[q]}\;\VJ[q]\,e^{j(\phi_n[q]+\vartheta_n[q])}=x_n[q],\qquad n=1,\dots,N.
\label{eq:conditions}
\end{equation}
The expressions in \eqref{eq:aim2_conditions} and \eqref{eq:conditions} represent $2N+2$ real conditions on the $2N+2$ settings, which hold if and only if \Cref{aim:reproduction,aim:power} are met: \eqref{eq:conditions} gives the $2N$ conditions of \Cref{aim:reproduction}, as many as the real degrees of freedom of the target $\bm x[q]\in\mathbb C^N$, so that no transmitter can reproduce every target with fewer than $2N$ settings, and \eqref{eq:aim2_conditions} adds the two of \Cref{aim:power}. Solving \eqref{eq:aim2_conditions} and \eqref{eq:conditions} jointly gives the following theorem.
\begin{theorem}[Both aims]
\label{thm:exact}
If $\Zone\le1/\Gs$, then for any target $\bm x[q]$ with $\|\bm x[q]\|>0$, the transmitter meets both \Cref{aim:reproduction,aim:power} in hold interval $q$ if and only if its
settings satisfy
\begin{align}
X_n[q]&=-\Zone\sqrt{\frac{\|\bm x[q]\|^2}{\Zone\Gs\,|x_n[q]|^2}-1},\label{eq:rule_X}\\
\Bc[q]&=-\sum_{n=1}^{N}\frac{|X_n[q]|}{\Zone^2+X_n^2[q]},\label{eq:rule_B}\\
\vartheta_n[q]&=\angle x_n[q]-\arctan\frac{|X_n[q]|}{\Zone},\label{eq:rule_phase}\\
P_{\mathrm{out}}[q]&=\|\bm x[q]\|^2,\label{eq:rule_drive}
\end{align}
where the phases are modulo $2\pi$, and a branch with $x_n[q]=0$ is open and its phase is arbitrary. If
$\Zone>1/\Gs$, no settings meet both aims for a target $\bm x[q]$ for which $\Zone\Gs\max\limits_n|x_n[q]|^2>\|\bm x[q]\|^2$ holds.
\end{theorem}
\begin{IEEEproof}
See Appendix~\ref{app:proof_thm1}.
\end{IEEEproof}

We call \eqref{eq:rule_X}--\eqref{eq:rule_drive} the \emph{setting rule} of the transmitter. \Cref{alg:ideal} collects
it as the program that the digital controller runs once per hold interval. It takes $O(N)$ operations: every step is a
scalar expression per branch or a sum over the branches, without a matrix inversion or an iteration, and it needs no
data other than the current sample $\bm x[q]$.

Each line of the setting rule has a simple reading. By \eqref{eq:Gn}, the reactance \eqref{eq:rule_X} gives branch $n$
the conductance $G_n[q]=\Gs|x_n[q]|^2/\|\bm x[q]\|^2$: every branch conducts in proportion to the power that it
delivers, and the conductances of the branches add up to the design load $\Gs$ of the PA. Since a reactance can only
lower the conductance of a branch below $1/\Zone$, no branch can take more than the fraction $1/(\Zone\Gs)$ of the
sample power, so a target on one antenna needs $\Zone\le1/\Gs$, i.e., a branch
resistance that does not exceed the source resistance $1/\Gs$ of the PA. The reactances also leave the susceptance
$\sum_nB_n[q]$ at the junction, and the compensation \eqref{eq:rule_B}, which is $-\sum_nB_n[q]$ by \eqref{eq:Bn},
cancels it, so that the junction presents to the PA its design load, $\YJ[q]=\Gs$, in every hold interval. The ratio
$|\Bc[q]|/\Gs$ is the reactive power that the reactances and the compensation exchange per unit of delivered power.
This ratio, for any $\Zone$ and every target that the setting rule serves, is largest for a target $\bm x[q]$ with elements of equal magnitude, i.e., when all antennas are presented with the same power, where \eqref{eq:rule_X} and \eqref{eq:rule_B} give its value, so that
\begin{equation}
\frac{|\Bc[q]|}{\Gs}\ \le\ \sqrt{\frac{N}{\Zone\Gs}-1}.
\label{eq:comp_bound}
\end{equation}
Note that $|\Bc[q]|/\Gs$, for a given target, and its bound in \eqref{eq:comp_bound} grow as the branch resistance $\Zone$ falls. Hence, $\Zone=1/\Gs$ is the design that covers every
target with the least reactive power, which then ranges from zero, for a target on one antenna, to $\sqrt{N-1}$ times
the delivered power. With lossy elements this reactive power costs loss, and \Cref{sec:numerical} therefore evaluates
a branch resistance above $1/\Gs$, which limits the power fraction that a branch can take.

With $\YJ[q]=\Gs$, the junction voltage is in phase with the source current, and the phase shifter
\eqref{eq:rule_phase} adds the phase of the target and takes back the phase $\phi_n[q]$ of \eqref{eq:phin}, by which
the branch current leads the junction voltage. Finally, \eqref{eq:rule_drive} sets the available power of the PA to the
sample power through the amplitude $A[q]$ of the tone. This amplitude is one real number per hold interval, and the
envelope that the PA amplifies is proportional to $\|\bm x[q]\|$, i.e., set by the sample power of the array and not by one antenna signal. For a zero
target the amplitude is zero, both aims hold trivially, and the other settings are immaterial.

By \Cref{thm:exact} and \Cref{lem:equivalence}, the transmitter reproduces $x_n^{\mathrm{rf}}(t)$ of
\eqref{eq:zoh_rf} at every synthesis port, so the spectrum of its signal there is identical to that
of the fully-digital reference.  

\begin{algorithm}[tbp]
\caption{Per-interval programming of the ideal transmitter ($O(N)$).}
\label{alg:ideal}
\begin{algorithmic}[1]
\Require target $\bm x[q]\neq\bm 0$; constants $\Zone$ and $\Gs$ with $\Zone\le1/\Gs$
\Ensure reactances $X_n[q]$, compensation $\Bc[q]$, phases $\vartheta_n[q]$, available power $P_{\mathrm{out}}[q]$ of the PA
\State $X_n[q]\gets-\Zone\sqrt{\|\bm x[q]\|^2/(\Zone\Gs|x_n[q]|^2)-1}$ for all $n$ \Comment{\eqref{eq:rule_X}; open for $x_n[q]=0$}
\State $\Bc[q]\gets-\sum_n|X_n[q]|/(\Zone^2+X_n^2[q])$ \Comment{\eqref{eq:rule_B}}
\State $\vartheta_n[q]\gets\angle x_n[q]-\arctan(|X_n[q]|/\Zone)$ for all $n$ \Comment{\eqref{eq:rule_phase}}
\State $P_{\mathrm{out}}[q]\gets\|\bm x[q]\|^2$ \Comment{\eqref{eq:rule_drive}}
\State convert $X_n[q]$, $\Bc[q]$, $\vartheta_n[q]$ and the amplitude $A[q]$ that gives $P_{\mathrm{out}}[q]$ to control words
\end{algorithmic}
\end{algorithm}

\section{Numerical results}
\label{sec:numerical}

We have tested \Cref{thm:exact} numerically: the circuit of \Cref{fig:circuit} with ideal elements, $\Zone=1/\Gs$, and the settings of
\Cref{alg:ideal} reproduces the samples $\bm x[q]$ and loads the PA with $\Gs$ to machine precision, as \Cref{thm:exact} states. Hence, with ideal elements, the proposed transmitter achieves both \Cref{aim:reproduction,aim:power} and is thereby, from a receiver's point of view, indistinguishable from the fully-digital transmitter.

We now turn to the case when the proposed transmitter's elements have losses and limits, and dedicate this section to this more practical scenario. Moreover, we will compare the proposed transmitter with
the fully-digital transmitter. The fully-digital transmitter is taken with the ideal signal, and only its supply power is modeled. We will use a 5G New Radio (NR) signal with a bandwidth of 100\,MHz at a carrier frequency of 3.5\,GHz for the evaluations and comparisons.

\subsection{Channel and fully-analog transmitter setup}
\label{subsec:num_setup}

\begin{table}[!t]
\centering
\caption{Channel setup, after the urban macro (UMa) scenario of \cite{3gpp38901}.}
\label{tab:setup}
\footnotesize
\begin{tabular}{@{}p{0.2\linewidth}p{0.74\linewidth}@{}}
\toprule
Signal & NR, bandwidth 100\,MHz at $\fc=3.5$\,GHz, $\Delta f=30$\,kHz ($K=4096$, $\Kact=3276$, $\fs=122.88$\,MHz)\\
Array & planar, half-wavelength spacing; $N=16$, 32, \dots, 1024 ($2\times8$, $4\times8$, \dots, $32\times32$)\\
Users & $U=4$, 8, 12, 16, 24, 32 with $N\ge4U$; azimuth uniform over $\pm60^\circ$, elevation $2.7^\circ$ to $34^\circ$ below the array (as for users spread uniformly over the sector at 35 to 500\,m, 23.5\,m below the array); at least 0.7 beamwidths apart\\
Precoder & ZF with equal transmit power per user\\
Channels & NLoS type: UMa clusters of \cite[Sec.~7.5]{3gpp38901} with median spreads; LoS type: the same with a LoS path 9\,dB stronger than the clusters together\\
Link & path loss $L_{\mathrm p}=131$\,dB for every user\\
Noise & power spectral density $-174$\,dBm/Hz\\
Instances & 500 (200 for the rates; each instance identical for both transmitters)\\
\bottomrule
\end{tabular}
\end{table}

The scenario on which we will evaluate the proposed and the fully-digital transmitters is given in \Cref{tab:setup}. In short, the transmitters will serve $U$ users over the channel $\bm H_k\in\mathbb C^{U\times N}$ on subcarrier
$k$ using zero-forcing (ZF) precoding. All users have the same path loss, so a user enters only through its azimuth and elevation. We will evaluate both line-of-sight (LoS) and non-line-of-sight (NLoS) channels. The hold rate is $\nu\fs=245.76$\,MHz, i.e., $\nu=2$: the first image of the held waveform then begins 196\,MHz
from the carrier, where the five-pole BPF of \Cref{tab:sets} attenuates by about 55\,dB.

Moreover, we will evaluate the proposed transmitter using the component values specified in \Cref{tab:sets}.
\Cref{tab:sets} gives two
sets of values for the components of the transmitter: i) \emph{now} provides reported values of the components, except for $P_{\mathrm{ctrl}}$, $P_{\mathrm{fix}}$, $L_{\mathrm x}$ and $\eta_{\mathrm{drv}}$, which are our estimates, and ii)
\emph{future} is our estimate of the components' values in the future based on projection. We use the values in \Cref{tab:sets} to model the power expenditure and the data rates of the proposed transmitter, which are explained in the following. \Cref{subsec:num_limits} states how far the results depend on the four estimates $P_{\mathrm{ctrl}}$, $P_{\mathrm{fix}}$, $L_{\mathrm x}$ and $\eta_{\mathrm{drv}}$.

\begin{table*}[tp]
\centering
\caption{The fully-analog transmitter at 3.5\,GHz: its design point and the two parameter sets, with the
basis of every entry.}
\label{tab:sets}
\footnotesize
\begin{tabularx}{\textwidth}{@{}lllY@{}}
\toprule
Quantity & \emph{now} & \emph{future} & Basis\\
\midrule
level $a$; range $D$; probability $\delta$ & \multicolumn{2}{l}{6.07; 20.5\,dB; $10^{-2}$ (both sets)} & chosen, see the text\\
hold rate $\nu\fs$ & \multicolumn{2}{l}{245.76\,MHz (both sets)} & chosen, see the text\\
$\eta_0$; $c$ in $10^{-5}/(\mathrm{W\,GHz^2})$ & 0.72; 2.8 & 0.82; 1.4 & \emph{now}: fit to data sheets\textsuperscript{a}; \emph{future}: $\eta_0$ reported for a device of 12\,W \cite{saad2010invf}, $c$ projected\\
highest-power device; $L_{\mathrm c}$ per stage & 400\,W; 0.2\,dB & 800\,W; 0.1\,dB & \emph{now}: data sheets\textsuperscript{a}; \emph{future}: projected\\
$g_{\mathrm{PA}}$; $\eta_{\mathrm{drv}}$ & 13\,dB; 0.40 & 16\,dB; 0.60 & \emph{now}: $g_{\mathrm{PA}}$ from a data sheet\textsuperscript{a}, $\eta_{\mathrm{drv}}$ assumed; \emph{future}: projected\\
law of the PA & class B or Doherty & saturated over 10\,dB & \emph{now}: see the text; \emph{future}: projected, cf.\ \cite{bartolotti2026classe}\\
$Q_C$; $Q_L$; $r$ & 40; 100; 6.7 & 120; 200; 6.7 & \emph{now}: reported\textsuperscript{b}; \emph{future}: $Q_C$ reported\textsuperscript{b}, $Q_L$ and $r$ projected\\
$L_{\mathrm r}$ & 0.58\,dB & 0.23\,dB & derived: \eqref{eq:num_loss_1}, with $\kappa=1.85$ and $\sqrt{a-1}=2.25$\\
$L_{\vartheta}$ & 0.80\,dB & 0.36\,dB & \emph{now}: measured\textsuperscript{c}; \emph{future}: derived\textsuperscript{c}\\
$Q_u$; $L_{\mathrm f}$ & 3200; 0.27\,dB & 4600; 0.19\,dB & $Q_u$ reported, $L_{\mathrm f}$ derived\textsuperscript{d}\\
$L_{\mathrm x}$ & 0.70\,dB & 0.48\,dB & \emph{now}: estimated\textsuperscript{e}; \emph{future}: projected\\
$L_{\mathrm h}$ & 0.19\,dB & 0.19\,dB & derived: \eqref{eq:num_loss_2} with $\nu=2$, $\chi=0.80$\\
$L_{\mathrm{tot}}$ & 2.54\,dB & 1.45\,dB & sum\\
$P_{\mathrm{ctrl}}$ & 75\,mW & 40.5\,mW & \emph{now}: estimated\textsuperscript{f}; \emph{future}: projected\\
$P_{\mathrm{fix}}$ & 3.24\,W & 3.24\,W & estimated\textsuperscript{g}\\
\bottomrule
\addlinespace[3pt]
\multicolumn{4}{@{}p{\textwidth}@{}}{%
\textsuperscript{a}GaN transistors for the band around 3.5\,GHz, among them \cite{qorvo_qpd3800,qorvo_qpd3601,macom_gtrb384608}; highest-power device and $g_{\mathrm{PA}}$, at 3\,dB of compression, from \cite{macom_gtrb384608}; a hybrid rated for 350\,W has at most 0.15\,dB \cite{ttm_x3c35e3}.\par
\textsuperscript{b}\emph{Now}: GaAs and GaN varactors at 3.5\,GHz \cite{macom_mavr011051,amirpour2019hemvar}, air-core coil \cite{coilcraft_microspring}; $r$ is the minimum ratio of the capacitances at 2 and 20\,V specified in \cite{macom_mavr011051}; \emph{future}: silicon-on-glass varactors \cite{buisman2005}.\par
\textsuperscript{c}\emph{Now}: reflection type, $377^\circ$ at 3.7\,GHz, mean over its states, which vary by 1.3\,dB \cite{yang2023rtps}; \emph{future}: a delay of one period of the carrier dissipates the fraction $2\pi(1/Q_L+1/Q_C)$, to first order \cite{kishi1963}.\par
\textsuperscript{d}\emph{Now}: coaxial cavities, 3000 to 5000 at 1.8\,GHz; \emph{future}: below dielectric resonators \cite{mansour2004filters}. Five poles (Chebyshev, 0.01\,dB of ripple) dissipate $866/Q_u$\,dB over 100\,MHz \cite{cohn1959}.\par
\textsuperscript{e}0.1 to 0.2\,dB for the feed lines of 64 to 256 antennas in semi-rigid cable \cite{pasternack_rg402}; the rest for the matching network, the junction and the transitions.\par
\textsuperscript{f}22\,mW for a DAC of 8\,bit at the hold rate \cite{ribeiro2018dac}; 33\,mW for charging 2\,pF (diode and bias line) over the bias range of 20\,V \cite{macom_mavr011051}, i.e., $CV^2\nu\fs/6$ for a capacitance $C$ that is re-charged in every hold interval to independent voltages, uniform over $V$; 20\,mW for the driver.\par
\textsuperscript{g}1.1\,W for a synthesizer \cite{ti_lmx2594}; the rest an allowance for the stages ahead of the driver and for the clock of the control channels.}\\
\end{tabularx}
\end{table*}

\subsection{Component range and loss models}
\label{subsec:num_comp}

We evaluate the transmitter of \Cref{fig:splitter}. We refer to each tunable reactance as a \emph{tuner}, which is
realized as a varactor in series with an inductor. The compensation is realized as a fixed inductor in parallel
with a tunable capacitor. Each of the $2N+2$
settings reaches its element through a \emph{control channel}, which can be realized as a DAC with a driver,
applied once per hold interval.

Two limits keep the non-ideal transmitter from reproducing every sample $\bm x[q]$: the range of its tuners and the saturation of its PA, which are explained in the following.

\emph{Range:} The tuners have a \emph{range} $D$ and a \emph{level} $a$, which we define as follows. A tuner has
a reactance in the range $-\sqrt{D-1}\,\Zone\le X_n[q]\le0$. Inserting the two end points into \eqref{eq:Gn}, the conductance
of a branch, $G_n[q]$, spans from $1/(D\Zone)$ to $1/\Zone$, i.e., the range $D$ is the ratio of the largest to the
smallest conductance that a tuner can set. Since the setting rule gives branch $n$ the conductance
$G_n[q]=\Gs\,|x_n[q]|^2/\|\bm x[q]\|^2$ (\Cref{subsec:rule}), the branch can take the power fractions
$|x_n[q]|^2/\|\bm x[q]\|^2$ from $1/(D\Zone\Gs)$ to $1/(\Zone\Gs)$. We write the branch resistance as
$\Zone=N/(a\Gs)$, so that these power fractions span the interval $[a/(ND),\,a/N]$, i.e., a branch takes at most
$a$ times the mean power fraction $1/N$. The design $\Zone=1/\Gs$ of \Cref{subsec:rule}, which is a design for the
idealized transmitter, has the level $a=N$ and covers every target, but it is costly with lossy elements (see
$L_{\mathrm r}$ below). Here, for the non-ideal transmitter, we use a level $a<N$. This range limitation has
consequences only for the branches whose power fraction lies outside the interval $[a/(ND),\,a/N]$: the reactance
of such a branch is set to the nearer end point of its range, whereas the other settings follow
\eqref{eq:rule_B}--\eqref{eq:rule_drive} unchanged. The conductances of the branches then no longer add up exactly
to $\Gs$, so that $g^2[q]$ in \eqref{eq:scale} is slightly below one in this hold interval.

\emph{Saturation:} By \eqref{eq:rule_drive}, the power that the PA makes available in hold interval $q$ follows the
sample power $\|\bm x[q]\|^2$, and no PA can deliver more than its saturated power. We consider a PA that
\emph{saturates} at $b$ times its mean output power, where the \emph{back-off} $b$ is the multiple of its mean that
the sample power exceeds with the probability $\delta$, i.e.,
$\Pr\{\|\bm x[q]\|^2>b\,\mathrm E\{\|\bm x[q]\|^2\}\}=\delta$. Hence, if a target has a sample power above
$b\,\mathrm E\{\|\bm x[q]\|^2\}$, which occurs in the fraction $\delta$ of the hold intervals, the PA delivers its
saturated power and the reproduced vector is the target scaled by one factor,
$\hat{\bm x}[q]=\sqrt{b\,\mathrm E\{\|\bm x[q]\|^2\}}\;\bm x[q]/\|\bm x[q]\|$, i.e., the power fractions and the
phases at the antennas are those of the target, and only the total power is limited. A larger $\delta$ gives a
smaller back-off and thereby a more efficient PA, but a larger error.

We choose $D$ and $\delta$ such that the error of the reproduced signal stays below what NR requires for 256-QAM
(\Cref{subsec:num_signal}), and $a$ close to the value that gives the smallest error for this $D$; the values are
given in \Cref{tab:sets}.

Based on the above choices and the values in \Cref{tab:sets}, the proposed transmitter introduces power losses to the signal, which are modeled in the following.

\emph{Losses:} The loss between the PA and the antennas, in dB, is
\begin{align}
L_{\mathrm{tot}}&=L_{\mathrm r}+L_{\vartheta}+L_{\mathrm f}+L_{\mathrm x}+L_{\mathrm h},\label{eq:num_loss}\\
L_{\mathrm r}&=10\log_{10}\Big(1+\big(\sqrt{a-1}+\kappa\big)\Big(\frac{1}{Q_C}+\frac{1}{Q_L}\Big)\Big),\label{eq:num_loss_1}\\
L_{\mathrm h}&=10\log_{10}\Big(1+\frac{\pi^2\chi^2}{36\,\nu^2}\Big),\label{eq:num_loss_2}
\end{align}
where $L_{\vartheta}$, $L_{\mathrm f}$ and $L_{\mathrm x}$ are the insertion losses of the phase shifter, the BPF
and the fixed elements (matching network, junction and feed), respectively, $L_{\mathrm r}$ is the loss of the
reactive elements, and $L_{\mathrm h}$ is the loss due to the images of the held waveform, which the BPFs filter
out. The loss model of the reactive elements, \eqref{eq:num_loss_1}, follows from the reactive power that these
elements exchange, of which a capacitor and an inductor with the quality factors $Q_C$ and $Q_L$ dissipate the
fractions $1/Q_C$ and $1/Q_L$, respectively \cite{pozar2012}. By \eqref{eq:comp_bound} with $\Zone=N/(a\Gs)$, the
inductor of the compensation, and the capacitors of the branches and of the compensation together, each exchange
$\sqrt{a-1}$ times the delivered power, and the inductor and the varactor of every tuner exchange a further
$\kappa\triangleq\sqrt{D-1}/(r-1)$ times, where $r$ is the ratio of the largest to the smallest capacitance of the
varactor. The loss model of the images, \eqref{eq:num_loss_2}, follows from the spectrum of the held waveform
\eqref{eq:zoh_waveform}, which is that of the ideal waveform weighted by the response of the hold,
$\mathrm{sinc}^2(f/(\nu\fs))$ with $\mathrm{sinc}(u)\triangleq\sin(\pi u)/(\pi u)$ \cite{oppenheim2010}: over the
band $|f|\le\chi\fs/2$, the hold moves the fraction $\pi^2\chi^2/(36\nu^2)$ of the power into the images, to first
order, which the single PA delivers and the BPFs reject. As in \Cref{sec:transmitter}, every branch is taken as matched
behind its tuner, also for the images, i.e., the images are absorbed and do not return to the network.

\subsection{Supply-power models}
\label{subsec:num_model}

We now model the relationship between the supply power and the mean radiated power of the proposed transmitter, and use the model in \cite{golard2024power} for the fully-digital transmitter.

\emph{Supply power of the fully-analog transmitter $P_{\mathrm{FA}}$:} Let $P_{\mathrm{FA}}$ denote the supply power of the proposed fully-analog transmitter. Since the transmitter has one PA with its driver,
$2N+2$ control channels and a tone source, its supply power $P_{\mathrm{FA}}$ is given by
\begin{align}
P_{\mathrm{FA}}&=P_{\mathrm{fix}}+(2N+2)\,P_{\mathrm{ctrl}}+\frac{\bar P_{\mathrm{out}}}{\eta_{\mathrm{PA}}},
\label{eq:num_fa}\\
\bar P_{\mathrm{out}}&=10^{L_{\mathrm{tot}}/10}\,NP_{\mathrm{ant}},\label{eq:num_fa_1}\\
\frac{1}{\eta_{\mathrm{PA}}}&\triangleq\frac{1}{g_{\mathrm{PA}}\,\eta_{\mathrm{drv}}}+\frac{1}{\psi\,\eta_{\mathrm{sat}}},\qquad
\eta_{\mathrm{sat}}=\frac{\eta_0}{1+c\,P_{\mathrm{dev}}\fc^2},\label{eq:num_fa_2}
\end{align}
where $P_{\mathrm{fix}}$ is the fixed supply power, i.e., that of the tone source and of the other circuits that do
not depend on $N$ (\Cref{tab:sets}), $P_{\mathrm{ctrl}}$ is the supply power of one control channel,
$\bar P_{\mathrm{out}}$ is the mean power that the PA makes available, $\eta_{\mathrm{PA}}$ is the efficiency of the
PA with its driver, $P_{\mathrm{ant}}\triangleq\mathrm{E}\{\|\bm x[q]\|^2\}/N$ is the mean radiated power per
antenna, and $L_{\mathrm{tot}}$ is the total loss of \eqref{eq:num_loss}.

The model of the PA efficiency, $\eta_{\mathrm{PA}}$ in \eqref{eq:num_fa_2}, follows from the two stages of the PA
\cite{cripps2006}: the final stage, with the gain $g_{\mathrm{PA}}$ and the mean efficiency
$\psi\,\eta_{\mathrm{sat}}$, and its driver, with the efficiency $\eta_{\mathrm{drv}}$. Here, $\eta_{\mathrm{sat}}$
is the efficiency of the final stage at saturation and $\psi\le1$ is its mean efficiency relative to
$\eta_{\mathrm{sat}}$, which follows from the law of the PA and from the distribution of the sample power as
$\psi=\mathrm{E}\{v^2[q]\}/\mathrm{E}\{d(v[q])\}$, where $v[q]$ is the output amplitude relative to saturation and
$d(v)$ is the supply power relative to its value at saturation. For the set \emph{now}, we use the two classical
laws of a PA that works into a fixed load \cite{cripps2006}: class B, $d(v)=v$, and the ideal two-way Doherty PA with the transition $\alpha$ that maximizes $\psi$,
$d(v)=\alpha v$ for $v\le\alpha$ and $d(v)=(1+\alpha)v-\alpha$ otherwise, which are a lower and an upper value,
since measured Doherty PAs fall short of the ideal law. For the set \emph{future}, the PA keeps
$\eta_{\mathrm{sat}}$ over the upper 10\,dB of its output power. The model of the saturated efficiency,
$\eta_{\mathrm{sat}}$ in \eqref{eq:num_fa_2}, has the same dependence on the power of the device and on the carrier
frequency as the PA efficiency of the fully-digital transmitter, given in \eqref{eq:num_fd} below and taken from \cite{golard2024power}. In \eqref{eq:num_fa_2}, $P_{\mathrm{dev}}$ is the
saturated power of the device in W, $\fc$ is in GHz, and $\eta_0$ and $c$ are fitted to data sheets
(\Cref{tab:sets}). If $b\,\bar P_{\mathrm{out}}$ exceeds the saturated power of the highest-power device, the PA combines
several devices, and each two-way combining stage adds $L_{\mathrm c}$ to $L_{\mathrm{tot}}$.

\emph{Supply power of the fully-digital transmitter $P_{\mathrm{FD}}$:} Let $P_{\mathrm{FD}}$ denote the supply power of the fully-digital transmitter. The model of $P_{\mathrm{FD}}$ is taken from
\cite{golard2024power}, whose parameters were estimated from measurements on site and from the
documentation of commercial radio units, and is given by
\begin{equation}
\begin{aligned}
P_{\mathrm{FD}}&=N\Big(P_{\mathrm{TRX}}+\frac{P_{\mathrm{ant}}}{\eta_{\max}}\Big),\\
P_{\mathrm{TRX}}&=0.18\sqrt{B_{\mathrm w}P_{\mathrm{ant}}},\qquad
\eta_{\max}=\frac{0.38}{1+10^{-4}P_{\mathrm{ant}}\fc^2+1/P_{\mathrm{ant}}},
\end{aligned}
\label{eq:num_fd}
\end{equation}
where $P_{\mathrm{TRX}}$ is the supply power of one transmit chain in W, $P_{\mathrm{ant}}$ is the mean radiated power per antenna in W, $B_{\mathrm w}$ is the bandwidth in MHz, $\fc$ is the carrier frequency in GHz, and $\eta_{\max}$ is the efficiency of a
PA, with every PA rated for the power of the operating point. We note that
\eqref{eq:num_fd} is the \emph{transmit side} of the model given in \cite{golard2024power}, i.e., its PAs and transmit chains, without its other terms, among them the receive chains and the common circuits (frequency synthesis, clock generation and general control), which a fully-analog unit needs as well. The model in \cite{golard2024power} is stated for 1 to 64 chains, 1 to 80\,W per PA and 10 to 200\,MHz, with an uncertainty of
10 to 20\,\%. When we provide results for the fully-digital transmitter that are below 1\,W per antenna, we extrapolate the model, in which case the supply power of a PA
tends to $1/0.38=2.63$\,W, however
small its output. The figures mark where the model is used outside its stated range.

We note that the PA model of the set \emph{now} is consistent with this baseline, i.e., for the signal of one
antenna of the fully-digital transmitter at 10 to 80\,W and the typical back-off of 8\,dB
\cite{golard2024power}, the PA efficiency in \eqref{eq:num_fd} lies between those that the set \emph{now} gives
with class B and with the ideal Doherty law.

\subsection{Radiated signal and sum rate}
\label{subsec:num_signal_rate}

Both transmitters, the fully-analog and the fully-digital, aim at radiating the vector $\bm x[q]$ in order to transmit the information $\bm s_k=\bm W_k\bm d_k$ of \Cref{sec:model} on subcarrier $k$ of an OFDM symbol,
where $\bm W_k$ is the ZF precoder with equal power per user and $\bm d_k=[d_{1,k},\dots,d_{U,k}]^T$ holds the data
symbols of the users (which are assumed to be independent, zero mean, and with unit power).

We assume that the fully-digital transmitter radiates exactly the target vector $\bm x[q]$ and we do not go into the limitations that the fully-digital transmitter might have in reproducing this vector $\bm x[q]$, which do exist for a practical fully-digital transmitter. Hence, for the fully-digital transmitter, we only take into account its supply power via the model in \eqref{eq:num_fd}.

The fully-analog transmitter radiates $\bm x[q]$ exactly only with ideal elements (\Cref{thm:exact}). However, with practical elements, the range of
its tuners and the saturation of its PA (\Cref{subsec:num_comp}) keep it from reproducing the samples $\bm x[q]$ in
the hold intervals in which they act, and this error spreads over all subcarriers. Let $\hat{\bm x}[q]$ denote the
vector that the fully-analog transmitter radiates in hold interval $q$ in place of the target $\bm x[q]$, and let
$\hat{\bm s}_k$ denote the component of the radiated signal on subcarrier $k$, which is obtained from the samples
$\hat{\bm x}[q]$ of the OFDM symbol by a DFT, in the same way as $\bm s_k$ is obtained from $\bm x[q]$. We write
this component as
\begin{equation}
\hat{\bm s}_k=\hat{\bm W}_k\bm d_k+\bm e_k,
\label{eq:num_signal}
\end{equation}
where $\hat{\bm W}_k$ is the ZF precoder $\bm W_k$ as distorted by the finite range of the tuners and the
saturation of the PA, and $\bm e_k$ models the remaining distortion, which is uncorrelated with all symbols.
We note that the transmitter still uses the ZF precoder $\bm W_k$; the matrix $\hat{\bm W}_k$ only reveals how
$\bm W_k$ is distorted in the radiated signal, and is obtained as
$\hat{\bm W}_k=\mathrm E\{\hat{\bm s}_k\bm d_k^H\}$, where the mean is over the data, for a given channel. For the fully-digital transmitter, $\hat{\bm x}[q]=\bm x[q]$, and thereby $\hat{\bm W}_k=\bm W_k$ and
$\bm e_k=\bm 0$. With $\bm h_{u,k}^T$ the row $u$ of $\bm H_k$, user $u$ has the SINR
\begin{equation}
\mathsf{SINR}_{u,k}=\frac{|\bm h_{u,k}^T\hat{\bm w}_{u,k}|^2}{\sum_{v\neq u}|\bm h_{u,k}^T\hat{\bm w}_{v,k}|^2+\mathrm E\{|\bm h_{u,k}^T\bm e_k|^2\}+L_{\mathrm p}\sigma^2},
\label{eq:num_sinr}
\end{equation}
where $\hat{\bm w}_{1,k},\dots,\hat{\bm w}_{U,k}$ are the columns of $\hat{\bm W}_k$ and the denominator holds the interference from the other users, the distortion and the noise, with $L_{\mathrm p}$ the path
loss and $\sigma^2$ the noise power over the occupied bandwidth (\Cref{tab:setup}). For the fully-digital transmitter, ZF
removes the interference, and \eqref{eq:num_sinr} is $NP_{\mathrm{ant}}\,g_{u,k}/(UL_{\mathrm p}\sigma^2)$ with
$g_{u,k}\triangleq1/[(\bm H_k\bm H_k^H)^{-1}]_{uu}$. For the fully-analog transmitter, $\hat{\bm W}_k$ and $\bm e_k$ follow
from its simulated signal (\Cref{subsec:num_signal}). The sum rate, in bit/s/Hz and with the mean over the channel
instances, is
\begin{equation}
R_\Sigma=\mathrm E\left\{\frac{1}{\Kact}\sum_{k\in\mathcal K}\sum_{u=1}^{U}\log_2\big(1+\mathsf{SINR}_{u,k}\big)\right\}.
\label{eq:num_rate}
\end{equation}

\subsection{The signal of the fully-analog transmitter}
\label{subsec:num_signal}

\begin{figure*}[!t]
\centering
\includegraphics[width=\textwidth]{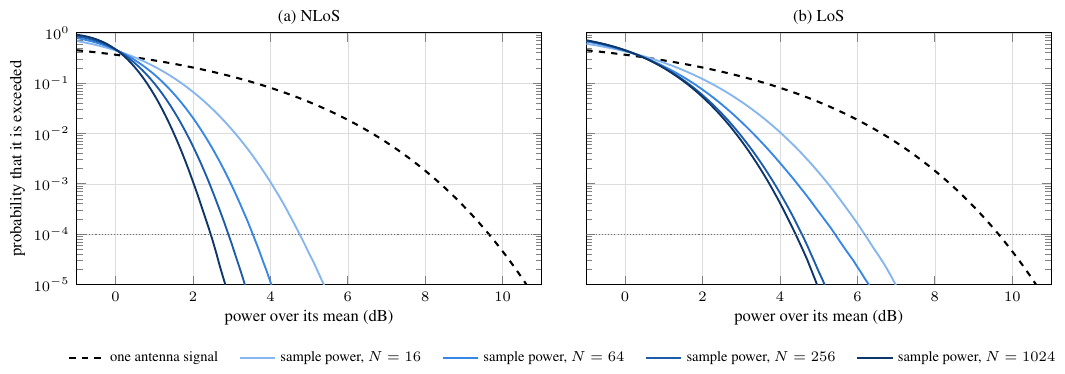}
\caption{Probability that the power exceeds a given multiple of its mean: one antenna signal, $|x_n[q]|^2$
(fully-digital PA), and the sample power $\|\bm x[q]\|^2$ (single PA). (a) NLoS. (b) LoS. $U=8$ ($U=4$ for
$N=16$). Dotted: probability $10^{-4}$.}
\label{fig:ccdf}
\end{figure*}

\emph{Error of the signal:} The two limits cause only a small error in the signal of the fully-analog
transmitter: the finite range of the tuners affects only the few branches whose power fraction lies outside it,
and the PA saturates only in the fraction $\delta$ of the hold intervals (\Cref{subsec:num_comp}). Simulated in
the time domain with both limits, the in-band error power relative to the signal is $-$36.6 to $-$31.6\,dB at the antennas, over all $N$
and $U$ and both channel types, which is below the $-29.1$\,dB that NR requires for 256-QAM \cite{3gpp38104}.

\emph{Power of the signal:} \Cref{fig:ccdf} compares the powers of the signals that the PAs of the two transmitters amplify: the sample power $\|\bm x[q]\|^2$ for the fully-analog transmitter and the power of one antenna signal, $|x_n[q]|^2$, for the fully-digital transmitter. The PA of the fully-analog transmitter has a less volatile signal to amplify, i.e., a signal with a lower peak-to-average power ratio, and can thereby operate more power-efficiently than the PAs of the fully-digital transmitter.

\subsection{Supply power at equal radiated power}
\label{subsec:num_gain}

\begin{figure*}[!t]
\centering
\includegraphics[width=\textwidth]{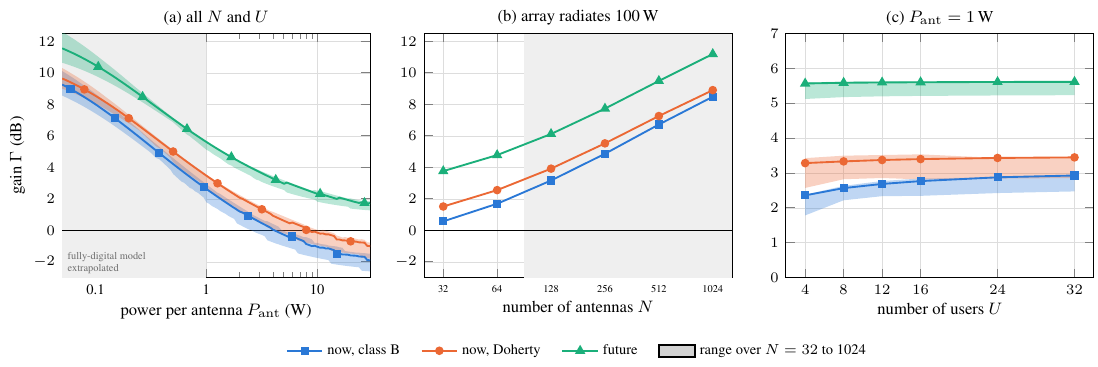}
\caption{Gain $\Gamma$ at equal radiated power (NLoS). (a) Against $P_{\mathrm{ant}}$; lines: $N=64$, $U=8$.
(b) Against $N$ when the array radiates 100\,W; $U=8$. (c) Against $U$ for $P_{\mathrm{ant}}=1$\,W; lines:
$N=128$. Bands: range over $N=32$ to 1024, in (a) also over $U=4$ to 32. Shaded: fully-digital model outside its
stated range, as it is for every $N>64$.}
\label{fig:gain}
\end{figure*}

We compare the power efficiency of the fully-analog transmitter and the fully-digital transmitter via the \emph{gain} $\Gamma$ defined by
\begin{equation}
\Gamma\triangleq10\log_{10}\frac{P_{\mathrm{FD}}}{P_{\mathrm{FA}}}\ \text{dB},
\label{eq:num_gain}
\end{equation}
under the constraints of: i) equal per-antenna mean radiated power, i.e., $P_{\mathrm{ant}}$ identical for both transmitters, ii) same array size, iii) the same users and channel instances. In the region where $\Gamma>0$ holds, the fully-analog transmitter draws less power than the fully-digital transmitter to achieve the same $P_{\mathrm{ant}}$. \Cref{fig:gain} shows $\Gamma$ in several scenarios, explained in the following.

\emph{\Cref{fig:gain}(a) (Gain vs.\ $P_{\mathrm{ant}}$):} The gain falls as the power per antenna grows. The reason is in the fully-digital transmitter.
By \eqref{eq:num_fd}, each of its PAs draws at least 2.63\,W, however little it radiates, and
becomes efficient only at several watts. The single PA of the fully-analog transmitter delivers the power of all $N$ antennas and therefore works at a high
output power, where it is efficient, at every operating point; however, all of its output passes the loss
$L_{\mathrm{tot}}$. At low power per antenna the floor of the $N$ PAs of the fully-digital transmitter dominates,
and the gain $\Gamma$ is large. At a few watts per antenna these PAs become efficient themselves, and the effects
of the loss $L_{\mathrm{tot}}$ become visible.

\emph{\Cref{fig:gain}(b) (Gain vs.\ $N$):} Transmitters are usually capped at a maximum radiated power. This figure shows the gain vs.\ the number of antennas when the cap is 100\,W. More antennas under this cap mean less power per antenna, so the gain grows with $N$.

\emph{\Cref{fig:gain}(c) (Gain vs.\ $U$):} This figure shows that the gain, as it is defined by its constraints, depends little on the number of users when $P_{\mathrm{ant}}=1$\,W.

\subsection{Sum rate at equal supply power}
\label{subsec:num_rate}

\begin{figure*}[!t]
\centering
\includegraphics[width=\textwidth]{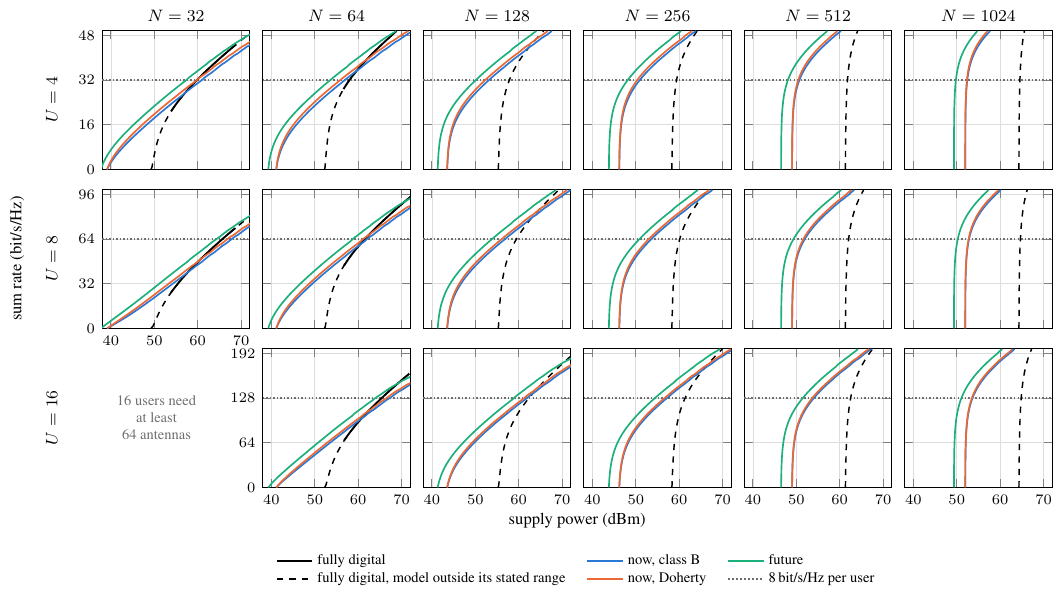}
\caption{Sum rate against the supply power when both transmitters have the same array of $N$ antennas (NLoS).
Columns: $N=32$ to 1024. Rows: $U=4$, 8 and 16. Dashed: fully-digital model outside its stated range
($P_{\mathrm{ant}}<1$\,W or $N>64$). Dotted: 8\,bit/s/Hz per user.}
\label{fig:same}
\end{figure*}

We now investigate the behavior of the data rates of the two transmitters under different scenarios. One constraint that we impose here is
$4U\le N\le1024$: at least $4U$ antennas, so that ZF precoding works well, and at most 1024 antennas, the largest array that we simulated. For a given supply power, \eqref{eq:num_fa} or \eqref{eq:num_fd} is solved for $P_{\mathrm{ant}}$, and \eqref{eq:num_rate} gives the sum rate.

\emph{\Cref{fig:same} (Rate vs.\ supply power for fixed $N$):} First note that every sum-rate curve begins to rise from zero at the supply power that each transmitter draws before it can have left-over power to radiate: the floor of its $N$ PAs for the fully-digital transmitter, and
$P_{\mathrm{fix}}+(2N+2)P_{\mathrm{ctrl}}$ for the fully-analog transmitter, which is an order of magnitude less.
Just above
its starting point, the fully-digital transmitter radiates very little per antenna, where its PAs are
inefficient, and this is the point where the fully-analog transmitter achieves the highest sum-rate gain. As
the supply power grows, so does the power per antenna, the gain of \Cref{fig:gain}(a) shrinks, and on
the small arrays the sum rate of the fully-digital transmitter overtakes that of the fully-analog transmitter for the set \emph{now}. On a larger array the
same radiated power is shared among more antennas, so this happens at a higher supply power and a
higher sum rate, and on the largest arrays not within the range shown. The more users there are, the more supply power is needed by both transmitters to serve each user with 8\,bit/s/Hz.

\begin{figure*}[!t]
\centering
\includegraphics[width=\textwidth]{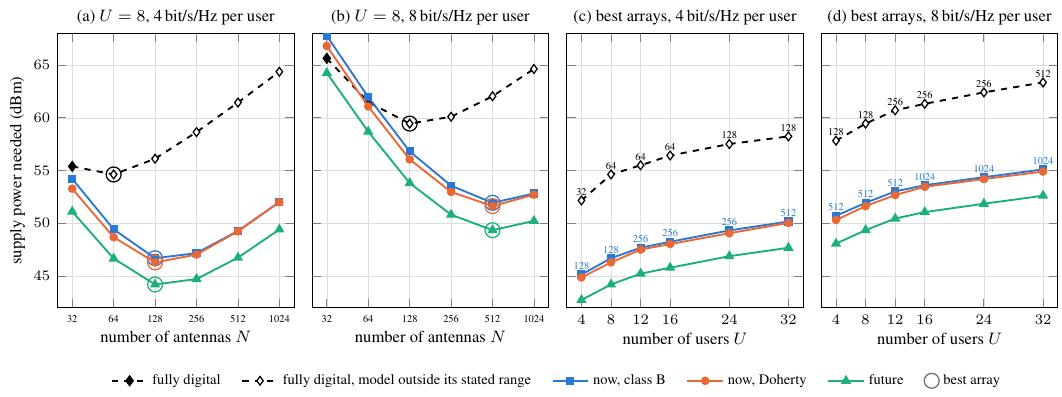}
\caption{Supply power needed for a given sum rate (NLoS). (a), (b) Against $N$, for $U=8$; circles: best array.
(c), (d) Against $U$, each transmitter with its best array, whose $N$ the small numbers give (fully digital, and
\emph{now} with class B). Open markers: fully-digital model outside its stated range.}
\label{fig:need}
\end{figure*}

\emph{\Cref{fig:need} (Supply power for a fixed per-user rate vs.\ $N$ and vs.\ $U$):} A base-station designer usually is not constrained explicitly by the array size. Instead, the explicit constraints are the supply power, the power efficiency and the delivered sum rate, which are factors that then influence the array size. We investigate this here, where we constrain the delivered sum rate to the users and let each transmitter choose its own best array size that would deliver this sum rate with minimum supply power. \Cref{fig:need}(a) and (b)
show the supply power that an array of $N$ antennas needs to deliver a given sum rate. As can be seen, for both transmitters, each curve has a
minimum: with few antennas much power must be radiated, and with many antennas the antennas
themselves draw the power. Because an additional antenna costs the fully-analog transmitter far less than the fully-digital transmitter, its
minimum lies at a larger array and at a lower supply power. With this in mind, \Cref{fig:need}(c) and (d) show the supply power as a function of the number of
users when each transmitter chooses its best array size to deliver the required per-user data rate.

\begin{figure*}[!t]
\centering
\includegraphics[width=\textwidth]{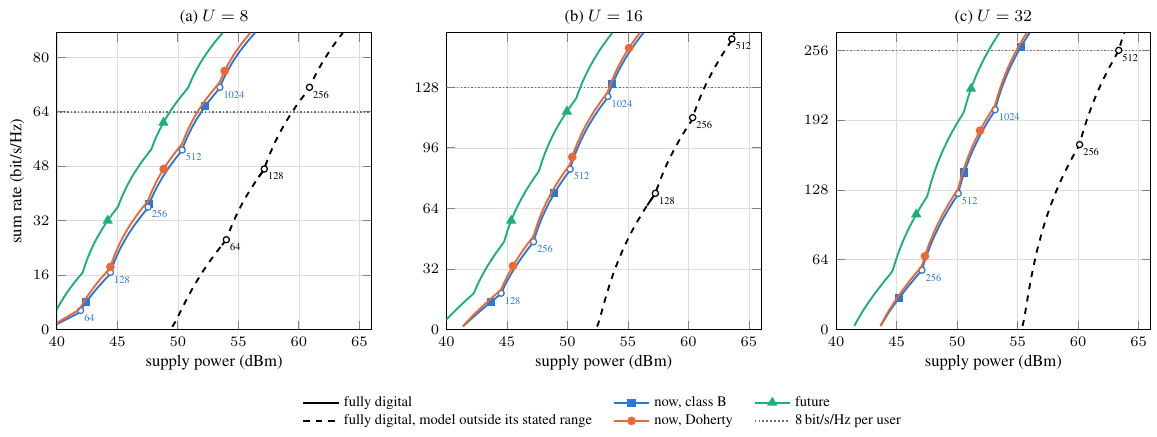}
\caption{Sum rate against the supply power when each transmitter has its best array (NLoS). Circles and numbers:
the array from this point of a curve on (fully digital, and \emph{now} with class B). The rate axes end where the
fully-analog transmitter would take more than 1024 antennas. Dashed and dotted as in \Cref{fig:same}.}
\label{fig:best}
\end{figure*}

\emph{\Cref{fig:best} (Sum rate vs.\ supply power for fixed $U$ and for each transmitter its own best $N$):} This evaluation is similar to the one in \Cref{fig:need}, however here we fix the number of users, let each transmitter choose, at every supply power, the array size that gives the highest sum rate, and then show the sum rate as a function of the supply power. Both transmitters move to select larger arrays as the supply power grows, and at the same supply power, the sum rate of the fully-analog transmitter is larger than that of the fully-digital transmitter. Unlike with the same array, the sum rates do not approach each other but stay at an almost constant gap.

\begin{figure*}[!t]
\centering
\includegraphics[width=\textwidth]{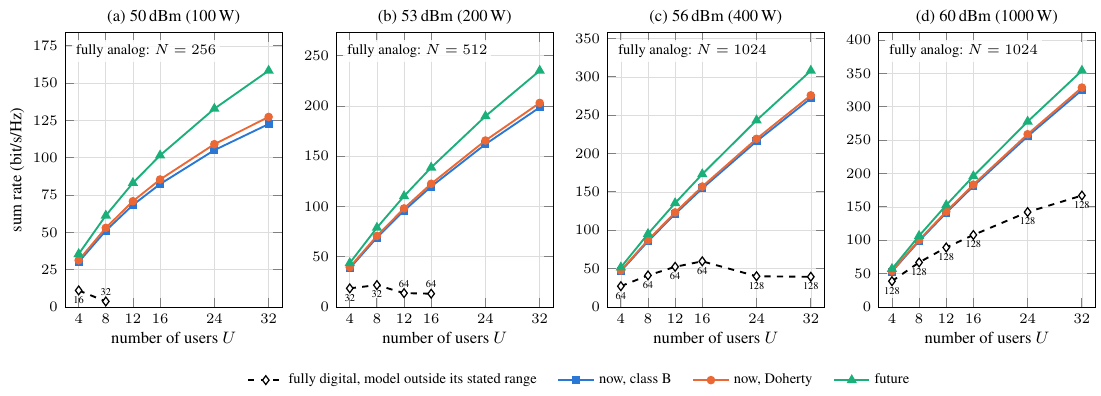}
\caption{Sum rate against $U$ at four supply powers (NLoS). The fully-analog transmitter has the array named in
each panel; the fully-digital transmitter has its best array, whose $N$ is given at each point, and no point where
it cannot supply $4U$ antennas. All its points are outside the stated range of its model.}
\label{fig:users}
\end{figure*}

\emph{\Cref{fig:users} (Sum rate vs.\ $U$ for fixed supply power and for each transmitter its own best $N$):} We now fix the supply power for both transmitters and ask them to serve $U$ users with this supply power. The fully-analog transmitter has its best array size for each panel, i.e., for each fixed supply power (256 in (a), 512 in (b), and 1024 in (c) and (d)). The fully-digital transmitter has its best array for the fixed supply power and for the given number of users. The
fully-analog transmitter has far more antennas than users, and its sum rate grows steadily with the
number of users: a further user costs it no supply power, and the array separates the users. The
fully-digital transmitter needs at least $4U$ chains, each with its floor. At the lower supply powers
it can serve only a few users, and where it can serve more, a larger number of users can force it to
a larger array, which leaves it less power to radiate. Its sum rate grows more slowly than that of the fully-analog transmitter, or falls.

\Cref{fig:gain,fig:same,fig:need,fig:best,fig:users} are for the NLoS type; in the LoS type, the gain of the set \emph{now} is lower by
at most 1.0\,dB and the supply power that the best arrays save by at most 1.0\,dB.

One of the important conclusions (or guidelines) from these evaluations is that the proposed fully-analog transmitter should be built with an array as large as possible, and then, based on the number of users and their per-user data rate demands, the power supply and the number of antennas it uses can be adjusted so that the transmitter works at its optimal power-efficiency point.

\subsection{What the results rest on}
\label{subsec:num_limits}

\emph{The settling of the network:} \Cref{ass:steady} neglects the time in which the network follows its settings.
The network is fast: its reactive elements store the energy that it passes in
$(\sqrt{a-1}+\kappa)/(2\pi\fc)=0.19$\,ns, i.e., 4.6\,\% of a hold interval, and this memory raises the error at the
antennas only from $-$35.3\,dB to $-$34.4\,dB for $N=64$ and $U=8$. The phase shifters are taken as memoryless
here, i.e., their response to a new setting is assumed to be short compared with the hold interval; their group delay is
0.45 to 0.65\,ns for the reflection type of the set \emph{now} \cite{yang2023rtps} and at most one period of the carrier,
$1/\fc=0.29$\,ns, for the delay type of the set \emph{future}.

\emph{The model of the fully-digital transmitter:} In \Cref{fig:same,fig:need,fig:best,fig:users}, this model is
mostly used outside its stated range, i.e., below 1\,W per PA or with more than 64 chains. The floor of 2.63\,W per
PA, on which the comparison at equal supply power rests, is therefore an extrapolation. With a quarter of this floor, the
set \emph{now} with its best arrays still needs 4.7--5.7\,dB less supply power than the fully-digital transmitter for 4 to
8\,bit/s/Hz per user and 4 to 32 users (class B).

\emph{The four estimates:} A driver efficiency of 0.30, twice the $P_{\mathrm{fix}}$, or 0.3\,dB more of
$L_{\mathrm x}$ each lowers the supply power that the best arrays save (\Cref{fig:need}(c) and (d)) by at most
0.7\,dB. Even with $P_{\mathrm{ctrl}}=0.43$\,W, which is reported for the drive circuit of a varactor surface
\cite{wang2023rispower} and is almost six times our estimate, the set \emph{now} with its best arrays needs
2.9--4.1\,dB less supply power than the fully-digital transmitter for 4 to 8\,bit/s/Hz per user and 4 to 32 users
(class B).

\emph{The match of the branches:} The network from the junction to the BPFs is not isolated: a wave that returns
into a branch, e.g., the images that a BPF reflects or the reflection of an antenna, is reflected again at the
tuner, with a phase that follows the data, and adds to the error at the antennas. The results assume that every
branch is matched behind its tuner, for the signal and for the images. An isolator between the phase shifter and
the BPF of each branch absorbs the returned waves; its insertion loss, about 0.3\,dB, is the 0.3\,dB more of
$L_{\mathrm x}$ considered above.

\emph{The power of the tunable elements:} The tunable elements of the set \emph{now} are reported for powers of a
fraction of a watt, which covers the best arrays (at most 0.10\,W per antenna); at the higher powers per
antenna in parts of \Cref{fig:gain,fig:same} and in \Cref{fig:users}(d), this set assumes that such elements are
scaled to the power.

\emph{Other assumptions:} The simulated signal does not include the resolution of the settings or the coupling
between the antennas.

\section{Conclusion}
\label{sec:conclusion}

We have presented a wideband fully-analog transmitter which, in the idealized case, completely emulates the
functionality of the idealized wideband fully-digital transmitter, so that, from the receivers'
point of view, the two transmitters are indistinguishable. We have described the architecture and the circuit of the proposed transmitter and derived its settings in the idealized case.

We have also numerically evaluated the proposed transmitter when lossy elements and other limitations were taken into account, and compared its performance with that of the fully-digital transmitter. The numerical results reveal that the proposed transmitter draws less supply power than a fully-digital transmitter at low radiated power per antenna. It can also afford many more antennas than the fully-digital transmitter and it then delivers the same sum rate with much less supply power. Prototyping the proposed transmitter in hardware is left for future work.

\appendices
\section{Proof of \Cref{thm:exact}}
\label{app:proof_thm1}

\begin{IEEEproof}
Let $\|\bm x[q]\|>0$. By \eqref{eq:scale} and \eqref{eq:arm_wave}, the transmitter meets both aims in hold interval $q$
if and only if its settings satisfy \eqref{eq:aim2_conditions} and \eqref{eq:conditions}. We first show that these
conditions lead to \eqref{eq:rule_X}--\eqref{eq:rule_drive}, one setting after the other, and then the converse.

\emph{Reactances.} The magnitude of \eqref{eq:conditions} gives $|\VJ[q]|^2G_n[q]=|x_n[q]|^2$. Summed over the
branches, it gives $|\VJ[q]|^2\GJ[q]=\|\bm x[q]\|^2$ by \eqref{eq:GJ}, so that $|\VJ[q]|^2=\|\bm x[q]\|^2/\Gs$ by
\eqref{eq:aim2_conditions}, and hence $G_n[q]=\Gs|x_n[q]|^2/\|\bm x[q]\|^2$. By \eqref{eq:Gn}, no reactance gives a
branch a conductance above $1/\Zone$, so this requires $\Zone\Gs|x_n[q]|^2\le\|\bm x[q]\|^2$ for every $n$. Since
$|x_n[q]|^2\le\|\bm x[q]\|^2$, this holds for every target if $\Zone\le1/\Gs$. If $\Zone>1/\Gs$, it fails for a
target with $\Zone\Gs\max_n|x_n[q]|^2>\|\bm x[q]\|^2$, such as a target on one antenna, for which
$\max_n|x_n[q]|^2=\|\bm x[q]\|^2$, and no settings meet both aims for such a target. For $\Zone\le1/\Gs$, the only
capacitive reactance that gives this conductance is \eqref{eq:rule_X}; a branch with $x_n[q]=0$ is open.

\emph{Compensation.} By \eqref{eq:Bn} with $X_n[q]\le0$, $B_n[q]=|X_n[q]|/(\Zone^2+X_n^2[q])$, so by \eqref{eq:BJ} the
second condition of \eqref{eq:aim2_conditions} holds if and only if \eqref{eq:rule_B} holds.

\emph{Phases.} With \eqref{eq:aim2_conditions}, \eqref{eq:VJ} gives $\VJ[q]=I_{\mathrm s}[q]/(2\Gs)$, which has the
phase of the source current, zero. For a branch with $x_n[q]\neq0$, the phase of \eqref{eq:conditions} is then
$\phi_n[q]+\vartheta_n[q]=\angle x_n[q]$, which is \eqref{eq:rule_phase} by \eqref{eq:phin}; for an open branch, both
sides of \eqref{eq:conditions} are zero, whatever its phase.

\emph{Amplitude.} With this junction voltage, $P_{\mathrm{out}}[q]=\Gs|\VJ[q]|^2$ by \eqref{eq:norton}, and
$|\VJ[q]|^2=\|\bm x[q]\|^2/\Gs$ by the first step, which gives \eqref{eq:rule_drive}.

\emph{Converse.} Let $\Zone\le1/\Gs$, and let the settings satisfy \eqref{eq:rule_X}--\eqref{eq:rule_drive}; then
\eqref{eq:rule_X} is real, since $\Zone\Gs|x_n[q]|^2\le\Zone\Gs\|\bm x[q]\|^2\le\|\bm x[q]\|^2$. By \eqref{eq:Gn},
$G_n[q]=\Gs|x_n[q]|^2/\|\bm x[q]\|^2$, so that $\GJ[q]=\Gs$ by \eqref{eq:GJ}; by \eqref{eq:Bn}, \eqref{eq:BJ} and
\eqref{eq:rule_B}, $\BJ[q]=0$: \eqref{eq:aim2_conditions} holds. Then \eqref{eq:VJ} gives $\VJ[q]=I_{\mathrm s}[q]/(2\Gs)$,
with zero phase and, by \eqref{eq:norton} and \eqref{eq:rule_drive}, with
$|\VJ[q]|^2=P_{\mathrm{out}}[q]/\Gs=\|\bm x[q]\|^2/\Gs$. Hence $\sqrt{G_n[q]}\,|\VJ[q]|=|x_n[q]|$ for every branch and,
by \eqref{eq:rule_phase} and \eqref{eq:phin}, $\phi_n[q]+\vartheta_n[q]=\angle x_n[q]$ for every branch with
$x_n[q]\neq0$: \eqref{eq:conditions} holds for every branch, and the transmitter meets both aims.
\end{IEEEproof}

\bibliographystyle{IEEEtran}
\bibliography{refs}

\end{document}